\documentclass[12pt]{article}
\usepackage{epsfig,amsfonts,amssymb}
\usepackage{hyperref}
\usepackage{upgreek}
\usepackage[normalem]{ulem}
\pdfoutput=1

\usepackage[margin=2.3cm]{geometry}
\usepackage{amsmath,amssymb,amsthm,bm}
\usepackage{hyperref}
\usepackage[dvipsnames]{xcolor}

\usepackage{amsmath,amssymb,bm,booktabs,array}

\usepackage[dvipsnames]{xcolor}

\usepackage{cite}
\usepackage{cite}

\usepackage{comment}

\def\ZZZ{{\hbox{ Z\kern-1.6mm Z}}}
\def\RRR{{\hbox{ R\kern-2.4mm R}}}
\def\CCC{{\hbox{ C\kern-2.0mm C}}}
\def\zzz{{\hbox{z\kern-1mm z}}}

\def\ZZZ{\mathbb{Z}}
\def\RRR{\mathbb{R}}

\newcommand{\vt}{\vartheta}

\newcommand{\qeq}{{\hbox{=\kern-2.3mm ? \kern.5mm }}}
\renewcommand{\qeq}{=}

\newcommand{\eps}{\epsilon}

\newcommand{\half}{{1\over 2}}
\newcommand{\wt}{\widetilde}
\newcommand{\wh}{\widehat}

\newcommand{\NN}{{\cal N}}

\newcommand{\be}{\begin{equation}}
\newcommand{\ee}{\end{equation}}
\newcommand{\ben}{\begin{eqnarray}\displaystyle}
\newcommand{\een}{\end{eqnarray}}

\newcommand{\refb}[1]{(\ref{#1})}

\newcommand{\sectiono}[1]{\section{#1}\setcounter{equation}{0}}

\def\one{{\hbox{ 1\kern-.8mm l}}}
\def\zero{{\hbox{ 0\kern-1.5mm 0}}}

\newcommand{\bea}[1]{\begin{eqnarray}\label{#1} }
\newcommand{\eea}{\end{eqnarray}}

\newcommand{\cL} {\{\hskip -4pt\{}

\newcommand{\ZZ}{\mathbb{Z}}
\renewcommand{\wt}[1]{\widetilde{#1}}
\newcommand{\gt}{\wt g}
\newcommand{\eL}{\epsilon_L}
\newcommand{\eR}{\epsilon_R}

\begin{document}

\baselineskip 24pt

\begin{center}

{\Large \bf Counting of BPS Black Hole Microstates \\ in N=6 String Compactification}

\end{center}

\vskip .6cm
\medskip

\vspace*{4.0ex}

\baselineskip=18pt

\begin{center}
{\bf
Priyadarshi Paul$^{1}$, Ashoke Sen$^2$, Shivam K. Sharma$^3$, \\ 
Omkar Shetye$^4$, Amitabh Virmani$^5$}
\end{center}

\vspace*{4.0ex}

\centerline{\small \shortstack{{}$^1$  School of Mathematical Sciences, Queen Mary University of London, \\
		Mile End Road  London E1 4NS, United Kingdom}}
		
\vspace*{1.0ex}

\centerline{\small
{}$^2$ International Centre for Theoretical Sciences, Bengaluru, Karnataka 560089, India}

\vspace*{1.0ex}

\centerline{  \small
\shortstack{{}$^3$ The Institute of Mathematical Sciences,\\
CIT Campus, Taramani, Chennai 600113, India}
 }

  \vspace*{1.0ex}

\centerline{ \small \shortstack{{}
{} $^4$ Instytut Fizyki Teoretycznej,
  Uniwersytet Jagiello\'nski, \\
  ul. \L{}ojasiewicza 11, 
  30-348 Krak\'ow,
  Poland}
  }

  \vspace*{1.0ex}

\centerline{  \small
{}$^5$ Chennai Mathematical Institute, 
    Kelambakkam, Tamil Nadu, India 603103 }

\vspace*{1.0ex}

\centerline{\small \texttt{priyadarshi.paul@qmul.ac.uk, ashoke.sen@icts.res.in, shivams@imsc.res.in,}}
\centerline{\small \texttt{omkar.sanjay.shetye@uj.edu.pl, avirmani@cmi.ac.in}}
\vspace*{5.0ex}

\centerline{\bf Abstract} \bigskip

We compute the index of 1/6 BPS dyons in N=6 supersymmetric string theory
and find its asymptotic expansion. The leading order result for the logarithm of the index
is consistent with the Bekenstein-Hawking formula for the entropy and logarithmic corrections
are consistent with the predictions of the semiclassical gravitational path integral. Our results
also provide tests of string string duality conjecture for this theory.

\vfill \eject

\tableofcontents

\sectiono{Introduction}

String theory has had tremendous success in 
matching the macroscopic and microscopic results for the index of supersymmetric black
holes. On the macroscopic side the index is computed from semiclassical gravity, while
on the microscopic side the index is computed from counting of states of a configuration of
branes. 
The original analysis compared the Bekenstein-Hawking entropy of
five dimensional black holes with the leading term in the asymptotic expansion of the
logarithm of the index of D-brane configurations carrying
the same charges\cite{9601029,9603060,9603078}. Since then  
the index has been calculated exactly in 
a wide class of theories, including $N=8$ and $N=4$ supersymmetric theories in four
space-time 
dimensions\cite{9607026,9903163,0505094,0506249,0510147,0605210,0607155,0609109}. 
On the macroscopic side one has been able to include the
effect of higher derivative terms using 
Wald's formula\cite{9711053,9812082,0009234,0506177} and 
logarithmic corrections using one
loop gravitational path integral\cite{1005.3044,1106.0080,1108.3842,1109.0444,
1404.1379,1505.01156,1905.13058}. 
Also, even though the original studies focussed on
computing the entropy on the macroscopic side, with the 
hope (based on some general 
arguments\cite{0903.1477}) that the entropy agrees 
with the logarithm of the index when the interactions 
are turned on, 
we now have a procedure to directly compute the index on the
macroscopic side\cite{1810.11442,2107.09062,2306.07322,2308.00038,2310.07763,2411.08260,2511.18771,2605.30417,2606.17149, 2610.12550}.  
This has been used to reproduce the earlier results on the logarithmic
corrections proportional to the 
logarithm of the overall scale of the charges\cite{2306.07322,2308.00038}, and also to
compute new terms proportional to logarithm of the ratios of electric and magnetic charges
for black holes carrying only NSNS 
charges\cite{2605.30417}. In all cases there has been perfect
agreement between the results on the macroscopic and the microscopic side whenever both
sides have been computed.

The progress on the microscopic and the macroscopic sides have not been uniform. On the
macroscopic side the computational procedure is universal, and once understood, can be applied
to all theories. This includes the 
string tree level contribution 
as well as the logarithmic terms coming from one loop contribution to 
the gravitational path
integral (see \cite{2610.27073} for a review of the results). 
On the microscopic side the counting techniques are not universal. In some
four and five dimensional theories preserving 32 and 16 supercharges, we have been able to
compute the index exactly for certain class of black holes. 
This provides us with a wealth of data that the macroscopic computations using gravitational
path integral can aspire to reproduce.
On the other hand, for several other theories
no result is available. This includes four dimensional theories with $N=6$ and $N=2$ 
supersymmetries. In these theories the microscopic counting can aspire to reproduce the
available macroscopic
results from the Bekenstein-Hawking entropy and the logarithmic corrections from one
loop gravitational path integral that have already been computed.

The goal of this paper is to partially  fill this gap by providing explicit microscopic
computation of the index of 1/6 BPS black holes in $N=6$ supersymmetric theory in
four space-time dimensions. This theory was constructed in 
\cite{9508064}.\footnote{D-brane bound states
in this theory were discussed in \cite{0805.3276}, and its perturbative BPS
spectrum and duality symmetries were analysed in \cite{2203.15130}. Black hole
solutions in a closely related class of compactifications with duality twists
were studied in \cite{2003.11034}.} We construct a
microscopic system in this theory 
out of Kaluza-Klein (KK) monopoles, NS 5-branes, fundamental
strings and momenta, which, at sufficiently strong coupling, would form a black hole
of finite area event horizon. We then explicitly compute the index of this system for a
fixed set of charges and compare the large charge limit of the logarithm of the index 
with the
macroscopic results. Both the Bekenstein-Hawking term and the logarithmic corrections
turn out to be in perfect agreement with the microscopic results.

The rest of the paper is organized as follows. In section \ref{ssystem} we describe the
orbifold of type II string theory on $T^6$ that leads to the $N=6$ supersymmetric string 
theory that we shall study. This preserves all the supersymmetries arising from the
holomorphic (right-moving) sector of the world-sheet and two of the four supersymmetries
arising from the anti-holomorphic (left-moving) sector of the world-sheet. In section
\ref{ssusy} we discuss the supersymmetries preserved by various constituents. Based
on this study we consider two types of configurations, 
consisting of NS 5-branes, KK monopoles,
fundamental strings (F1-branes) and momenta, preserving $1/6$-th of the supersymmetries.
Type I states preserve one of the four supersymmetries from the
right-moving sector of the world-sheet and break both the
supersymmetries from the
left-moving sector of the world-sheet. The  type II states break all the four supersymmetries
from the right-moving sector of the world-sheet and preserve one of the two supersymmetries
from the left-moving sector. 
In sections \ref{scount} and \ref{sfrs} we compute the index of a special class of type I 
states.
In section \ref{sasymp}  we compute the growth of the index for large
charges.  
In section \ref{sblack} we compare the results of section \ref{sasymp}
with the known results for the index from classical
Bekenstein-Hawking entropy and one loop logarithmic corrections  
and find perfect agreement between the microscopic and the macroscopic results.
While doing this analysis we find that if we want the electric charges $Q$
and the magnetic charges $P$
to be both big with $|Q^2|>> |P^2|$, 
so that higher derivative corrections and the string loop corrections
at the horizon are both under control, then 
we have to make a string string duality 
transformation\cite{9410167,9501030,9503124,9504027,9504047} 
that takes the type I states
to type II states, and then work in the weak coupling limit in the new duality frame.
Hence, as usual, the moduli space regime where we can compute the index microscopically
is different from the moduli space region where the black hole description is valid.
Even in this new duality frame, not all non-zero components of the electric charges 
are of the same order 
and not all
non-zero components of the magnetic charges are of the same order. However we 
show in section \ref{sduality} that by successive application of T-duality
and string string duality we can make all the non-zero charges
of the charge vector of the same order.
In section \ref{stypeii} we provide a test of this  duality symmetry
by directly
computing the index of a special class of type II system. This system is different
from the one that is reached from the original type I system by string string duality
transformation but is related to it by the more general duality transformation
described above. We find that for low lying states the indices match exactly, providing a
test of this conjectured duality.

Most of the technical part of the analysis is relegated to the appendices.
Appendix \ref{sgamma} contains some technical part of the analysis in  
section \ref{ssusy}. Appendix \ref{sbind} also provides some details of how the systems
considered in section \ref{ssusy} are bound together.
Appendix \ref{sa} provides some of the technical details for  the analysis
in section  \ref{sfrs}.
Appendix \ref{sb} provides the technical results needed for 
the analysis in section
\ref{sasymp} and appendix \ref{staudef} gives some of the technical details in
the analysis of section \ref{sduality}.
Appendix \ref{scaseii} provides
the technical part of the analysis of section \ref{stypeii}.

Since the analysis of the paper is somewhat technical, spread over several sections and
appendixes, we shall now summarize the main results. Our counting formula depends
on three charges $Q_1\in \ZZ$,   $Q_1\ge 1$, $n\in \ZZ/2$ and $J\in \ZZ$, 
which in the language of $\NN=4$ supersymmetric
theories represent the combinations  $-P^2/2$, $-Q^2/2$ and $Q \cdot P$ respectively. 
The index
of 1/6 BPS dyons carrying these charges is given by,
\be \label{eindexformintro}
B_{10}(Q_1,n,J)= 
4\,(-1)^J\,   \sum_{s\in \ZZ, s>0\atop s|Q_1,2n,J} \, s\, N(Q_1/s, n/s, J/s)\, ,
\ee
where 
\begin{equation}\label{entildeintro}
N(w,\ell ,j)=\sum_{s=0}^1 \, e^{-2\pi i s\ell} \,c^{(r,s)}(4\ell w-j^2)\, ,\qquad r=w\ {\rm mod}\ 2\, .
\end{equation}
$c^{(r,s)}$ are defined via the expansion,
\be\label{e4.3intro}
F^{(r,s)}(\tau,z)=\sum_{j\in \ZZ,\ m\in\ZZ/2}c^{(r,s)}(4m-j^2)\ e^{2\pi i m\tau}
e^{2\pi i j z}\, .
\end{equation}
where
\begin{eqnarray}\label{eseedintro}
&&  F^{(0,0)}=-\half\,\Theta_{D_4}(\tau)\,\phi_{-2,1}(\tau,z),\qquad
F^{(0,1)}=-\frac{2\,\vartheta_2(\tau,z)^2}{\vartheta_2(\tau)^2}, \nonumber\\
&&  F^{(1,0)}=\frac{\vartheta_4(\tau,z)^2}{\vartheta_4(\tau)^2},\qquad
F^{(1,1)}=\frac{\vartheta_3(\tau,z)^2}{\vartheta_3(\tau)^2}\, .
\end{eqnarray}
Here $\vt_i$ are Jacobi theta functions and 
\be 
\Theta_{D_4}(\tau)=\half(\vartheta_3(\tau)^4+\vartheta_4(\tau)^4)\, , \qquad
\phi_{-2,1}(\tau,z)=-\vartheta_1(\tau,z)^2/\eta(\tau)^6\, .
\ee

We also find a second formula for the same index, related to the first one via a  series of T-duality and string string duality transformations, that  takes the form
\be \label{edefZint}
\sum_{Q_1, n, J} (-1)^{J+1} B_{10}(Q_1,n,J) \, e^{2\pi i n\rho+2\pi i Q_1\sigma + 2 \pi i J v}
= Z(\rho,\sigma,v)
\ee
where $Z(\rho,\sigma, v)$ is the coefficient of the $u$ independent term in the expansion in
powers of $e^{2\pi i \lambda \cdot u}$ of
\begin{equation}\label{eprodintro}
 4\, e^{-2\pi i v} \prod_{w,j\in\ZZ, \ell\in \ZZ/2, \lambda\in D_4^*, \atop  w,\ell\ge 0, \,
 j< 0 \ {\rm for}\ w=\ell=0} 
\Big(1-e^{2\pi i(w\sigma +\ell \rho+j v+\lambda\cdot u)}\Big)^{-\wt N(w,\ell,j,\lambda)}\, .
\end{equation}
\begin{equation}
\wt N (w,\ell ,j, \lambda)= 2\,\eta_{w,\ell,\lambda} \,\wt 
c(4\ell w-j^2-2\lambda^2), \qquad \lambda\in D_4^*\, ,
\end{equation}
\be
\eta_{w,\ell,\lambda} = \begin{cases} 1 \ \hbox{if $w$ and $2\ell$ are both even and $\lambda\in D_4$}, \\
0 \ \hbox{if $w$ is even and $\lambda\not \in D_4$}, \\
0 \ \hbox{if $w$ is odd and $\lambda^2 \ne 2\ell$ mod 2}, \\
-1 \ \hbox{otherwise.}
\end{cases} 
\ee
and $\wt c $ is defined via the expansion:
\be
\phi_{-2,1}(\tau,z)=\sum_{m,j}\wt c(4m-j^2)\, e^{2\pi i m\tau}e^{2\pi i jz}\, . 
\end{equation}
$D_4$ and $D_4^*$ stand for $SO(8)$ root lattice and weight lattice respectively. $u$ is
an arbitrary four dimensional vector. We have tested the equality of the two expressions for low charges but have not proved it.\footnote{Note that $B_{10}(Q_1,n,J)$ defined 
through \refb{edefZint} is also
valid for  $Q_1=0$, but the $\sigma$-independent term in the expansion of
$Z(\rho,\sigma,v)$ has a pole at $v=0$ of the form $e^{-2\pi i v} / (1 - e^{-2\pi i v})^2$ and the
coefficient of $e^{2\pi i J v}$ in the expansion of this term depends 
on whether we expand this factor in powers
of $e^{2\pi i v}$ or $e^{-2\pi i v}$. This is related to the existence of walls of marginal stability
as in \cite{0803.1014}. There is no such ambiguity for the $Q_1\ge 1$ terms since the
pole at $v=0$ is not present in these terms.
}

The $N=6$ supersymmetric string theory studied in this paper is a $Z_2$ orbifold of type IIB string theory on $T^6$. One can also construct $N=6$ supersymmetric string theories from $Z_3$ orbifolds. Two different constructions of this kind exist. In the first, the $Z_3$ acts on all six left-moving coordinates of $T^6$, and there is no shift along a circle\cite{9809122}. In the second, the $Z_3$ acts on the four left-moving coordinates of $T^4$, together with a one-third unit of shift along $S^1$\cite{2203.15130}. This second construction is the $Z_3$ analog of the orbifold described in section \ref{ssystem}. It will be interesting to generalize our results to these $Z_3$ orbifolds.

\sectiono{$N=6$ compactification} \label{ssystem}

We consider type IIB string theory compactified on $T^4\times S^1\times \wt S^1$ with 
the moduli associated with $T^4$ adjusted so that the momentum and winding numbers
associated with $T^4$ take values in the product of two SO(8) weight lattices 
$D_4^*\times D_4^*$, -- one associated
with the left-movers and the other associated with the right-movers
with the constraint that the difference between the left momentum $p_L$ and the right
momentum $p_R$ lie in the root lattice $D_4$ of so(8):
\be \label{efirst}
p_L, p_R\in D_4^*, \qquad p_L-p_R\in D_4\, .
\ee
We label the coordinates
along $T^4$ by $X^6,X^7,X^8,X^9$. We now take an
orbifold of this theory by a $Z_2$ transformation $g$ that acts as
\begin{enumerate}
\item Reversal of sign of  all 
the left-moving coordinates associated with $T^4$ leaving the right-movers unchanged.
This is a symmetry of the lattice.  
On the world-sheet fermions its action is such that it preserves
two out of the four space-time supersymmetries coming from the left-moving sector.
We shall denote this part of the transformation by $\wt g$.
\item A half-unit of shift along $S^1$.
\end{enumerate}
The resulting theory has ${\cal N}=6$ supersymmetry in $D=4$, with two supersymmetries coming from the 
left-movers and four supersymmetries coming from the right-movers.

In this theory we construct a 
system consisting of a Kaluza-Klein monopole associated with $\wt S^1$,
an NS 5-brane along $T^4\times S^1$, fundamental strings along $S^1$ 
and momentum along $S^1$.
We denote by $\eL$, $\eR$ the supersymmetry parameters
of the left and the right sector, and label their components by three signs $(a,b,c)$:
\begin{itemize}
\item $a$: chirality in the two dimensions spanned by time and $S^1$. Positive momentum along
$S^1$ corresponds to positive chirality and negative momentum along $S^1$ corresponds to
negative chirality.
\item $b$: chirality in the four directions transverse to the 5-brane and the monopole ($\mathbb{R}^3\times\wt S^1$).  If we denote the tangent space SO(4) group as $SU(2)_+\times SU(2)_-$, then
the positive $b$ corresponds to spinor of $SU(2)_+$ and negative $b$ corresponds to spinor
of $SU(2)_-$. The Cartan generator of $SU(2)_-$  becomes the momentum along $\wt S^1$ in the
presence of the KK monopole.
\item $c$: chirality along $T^4$, defined in the same way as $b$, using representation of the tangent
space $so(4)$ algebra of $T^4$.
\end{itemize}
In type IIB both $\eL$ and $\eR$ have the same ten dimensional chirality, and we choose
conventions so that $abc=+$. Each allowed $(a,b,c)$ labels four real supercharges, giving 16
supercharges
in each sector. The transformation $\gt$ acts only on $\eL$ and keeps the
components with one value of $c$, which we take to be $c=+$. The 24 supercharges of the
${\cal N}=6$ theory are therefore in the convention described above,
\begin{equation} \label{e1.1}
\eL:\ (+,+,+),\ (-,-,+)\, ;\qquad \eR:\ (+,+,+),\ (+,-,-),\ (-,+,-),\ (-,-,+)\, .
\end{equation}

\sectiono{Supersymmetries preserved by the constituents} \label{ssusy}

\begin{table}
\begin{center}
\begin{tabular}{lll}
\toprule
Constituent & Condition on $\eL$ & Condition on $\eR$\\
\midrule
Kaluza-Klein monopole $\wt S^1$ & $b=+$ & $b=+$\\
NS 5-brane along $T^4\times S^1$ & $b=+$ & $b=-$\\
anti 5-brane & $b=-$ & $b=+$\\
fundamental string along $S^1$ & $a=-$ & $a=+$\\
anti-fundamental string along $S^1$ & $a=+$ & $a=-$\\
momentum along $S^1$ & $a=+$ & $a=+$\\
momentum along $\wt S^1$ bound to KK monopole & $b=+$ & $b=+$\\
\bottomrule
\end{tabular}
\end{center}
\caption{The supersymmetries preserved by each constituent. \label{t1}}
\end{table}

Each constituent is half-BPS in the original $N=8$ supersymmetric theory before taking
the orbifold, and therefore imposes a single condition on the parameters $a,b,c$.
Table \ref{t1} shows the condition imposed by each constituent. In this table an anti-brane
stands for a brane with opposite orientation.
Reversing the orientation of a constituent reverses both signs in its row. 
In writing the last row, we have used the fact that in the presence of the Kaluza-Klein
monopole, the angular momentum in $SU(2)_-$ appears as momentum along $\wt S^1$ 
in the four dimensional theory\cite{0503217}. Hence states carrying such momenta will break
the supersymmetries generated by spinors of $SU(2)_-$.

Combining the information from \refb{e1.1} and table \ref{t1},
we now label supersymmetries preserved by the various constituents.
\begin{itemize}
\item {\bf A single monopole} preserves,
\be
 \eL:\ (+,+,+), \qquad \eR:\ (+,+,+), \quad (-,+,-)\, .
 \ee
\item {\bf A single 5-brane} preserves 
\be
\eL:\ (+,+,+), \qquad \eR:\ (+,-,-), \quad (-,-,+)\, .
\ee
\item {\bf A single anti-5-brane} preserves 
\be
\eL:\ (-,-,+), \qquad \eR:\ (+,+,+), \quad (-,+,-)\, .
\ee
\end{itemize}
We now consider two different 1/6 BPS configurations.
\begin{enumerate}
\item {\bf Monopole and anti 5-brane} preserve $(+,+,+)$ and $(-,+,-)$ of $\eR$ and nothing from the
left sector. This is $1/3$-BPS. 
If we now add to this a fundamental string along $S^1$, then we preserve only the $(+,+,+)$ 
of $\eR$. After this we have no choice and must add positive momentum along $S^1$ to
preserve the same supersymmetry. 
This will be called configurations of type  I.
\item {\bf Monopole and 5-brane} preserve only $(+,+,+)$ of $\eL$. This 
state is already $1/6$-BPS.
After this we have no further choice, we must add anti-fundamental strings along $S^1$ and
positive momentum along $S^1$ in order to preserve this supersymmetry.
This will be called configurations of type II. 
\end{enumerate}

A $1/6$ BPS state in ${\cal N}=6$ supersymmetric theory breaks 20 supercharges. Hence the index
that counts such states is
\be \label{edefb10}
B_{10} =- {1\over 10!} {\rm Tr}\left[ (-1)^{2h} (2h)^{10}\right]\, ,
\ee
where the trace is taken over all states of zero net momentum and $h$ denotes the $J_3$
eigenvalue of the state in the rest frame. The way the 1/6 BPS states give non-zero contribution
to the trace is as follows. For every pair of fermion zero modes, ${\rm Tr}(-1)^{2h}$ vanishes 
since quantization gives a pair of degenerate states whose $h$ eigenvalues differ by $1/2$, but
${\rm Tr}[(-1)^{2h} 2h]$ does not vanish. So for getting a non-zero answer for the trace in the presence of
$2n$ fermion zero modes we need $n$ factors of $2h=2h_1+\cdots + 2h_n$ inside the trace.
The binomial expansion of $(2h)^n$ picks up a factor of $(-1)^{2h} (2h_1)\cdots (2h_n)$ and gives
non-zero contribution to the trace. This is why ${\rm Tr}[(-1)^{2h}(2h)^{10}]$ gets a non-zero contribution
from 1/6 BPS states, but vanishing contribution from non-BPS states which break all
supersymmetries and hence have 24 fermion zero modes.

The minus sign in \refb{edefb10} 
has the following significance. If we take a pair of
fermion zero modes of spin 1/2, then their quantization gives a two fold degenerate
state whose $h$ quantum number differ by $1/2$. It is customary to assign $h=\pm 1/4$
to the two states, and ${\rm Tr}(-1)^{2h} (2h)$ for this system take the value $i$. Hence ten\
such pairs will give a contribution of $i^{10}=-1$. The explicit minus sign in \refb{edefb10}
cancels this.

\sectiono{Counting formula for type I system} \label{scount}

We shall work with a system where the string coupling is small and the radii of
$S^1$ and $\wt S^1$ are large, with the radius of $\wt S^1$ much larger than that
of $S^1$. 
We shall also switch on supersymmetry preserving RR 2-form background that binds
the F1-brane to the NS anti-5-brane, -- this has been discussed in appendix \ref{sbind}.
In this limit the KK monopole is the heaviest object. The next heaviest is the
NS anti-5-brane, which can be treated as a probe in the KK monopole background.
Then comes the F1-string, momentum along $S^1$ and momentum along $\wt S^1$
in that order. We shall work under the assumption that a lighter object does not affect the
dynamics of a heavier object. Furthermore, for large size of $\wt S^1$ the KK monopole
geometry is almost locally flat. So the dynamics of the rest of the system in this background
can be treated as if they are placed in a flat background, except for two subtleties:
1) the NS anti-5-brane forms a loosely bound system with the KK monopole and this in turn
binds the other systems to the KK monopole, 2) the eigenvalue $j$ of the
third component of the angular 
momentum of a system bound to the KK monopole appears as $2j$ units of momentum
along $\wt S^1$. The NS anti-5-brane F1 string system is strongly coupled and hard to 
analyze directly, but we shall assume that in the limit we are working in, we can treat the
F1-string as almost free, except that it loses the modes transverse to the NS anti-5-brane due to
its binding to the NS anti-5-brane.

We shall now describe how the 20 zero modes arise in type I
system and, more importantly, what
conditions are imposed on the system in order to avoid appearance of additional zero 
modes. In this analysis we use the fact that for every broken supercharge we have
a fermion zero mode and the trace over such zero modes would make the
trace  of $(-1)^{2h}$ vanish unless we insert a $2h$ factor into the trace for every pair
of such zero modes. The only exception are the zero modes associated with broken
supercharges for which $b=-$ for systems that are placed in the background of
KK monopole. These carry charge under $SU(2)_-$, and 
as already mentioned in section \ref{ssystem}, these carry $J$ charge. Since we 
count states with fixed $J$ charge, or equivalently insert
a factor of $e^{2\pi i Jv}$ into the trace where $v$ is the chemical potential conjugate to $J$,
the trace over these zero modes do not vanish.

The  KK monopole breaks 12 supercharges and hence gives 
rise to 12 fermion zero modes, -- four from the left-moving sector and eight from 
the right-moving sector:
\ben \label{e3.1}
&& \hbox{unbroken}: \quad \eL:\ (+,+,+), \qquad \eR:\ (+,+,+), (-,+,-)\, , \nonumber \\
&& \hbox{broken}: \quad \eL:\ (-,-,+), \qquad \eR:\ (+,-,-), (-,-,+)\, .
\een
In flat space time the NS anti-5-brane 
preserves 12 supersymmetries and breaks 12 supersymmetries:
\ben\label{e3.2}
&&  \hbox{unbroken}: \quad \eL:\ (-,-,+), \qquad \eR:\  (+,+,+), (-,+,-)\, , \nonumber \\
&& \hbox{broken}: \quad \eL:\ (+,+,+), \qquad \eR:\ (+,-,-), (-,-,+)\, .
\een
This leads to 12 fermion zero modes.
However, among the supersymmetries preserved by the KK monopole, the NS anti-5-brane
breaks only four supersymmetries corresponding to
\be\label{e3.3}
\eL: (+,+,+) \, .
\ee
Hence these are genuine zero modes.
The rest eight fermion zero modes become interacting in the KK monopole background and
become part of the quantum mechanics that describes
the dynamics of the NS anti-5-brane moving in the KK monopole background. 
This system has a
unique ground state whose wave-function is the harmonic 2-form of Taub-NUT 
space\cite{9601085,9601097,0803.1014}.  
This leaves us
with a total of 16 fermion zero modes on the KK monopole
NS anti-5-brane system.\footnote{There
are also other bound states of the NS anti-5-brane to KK monopole 
that break more supersymmetries
and have additional zero modes which will make the contribution to the index 
vanish\cite{0605210}. So we shall not consider them here.}

Next we consider the effect of adding F1-brane and momentum to the NS anti-5-brane.
The dynamics of this system can be analyzed by forgetting about the KK monopole
background, -- {\it e.g.} we could take the KK monopole to be of large size so that
the background is almost flat. 
Of the 12 supersymmetries that are preserved by the NS anti-5-brane according to
\refb{e3.2}, 
the F1-brane breaks $(-,+,-)$ of $\eps_R$, producing four 
fermion zero modes. 
Of the eight remaining supersymmetries, the 
momentum along $S^1$ will break 
$(-,-,+)$ of $\eps_L$, producing four more fermion zero modes.
This would give $16+8=24$ fermion zero modes, making the contribution to the index vanish.
However a subtle effect of the KK monopole background prevents this from happening.
As already mentioned in section \ref{ssystem},
when we place the NS $\bar 5$-brane-F1 brane at the center of the KK monopole, the angular momentum
of the NS$\bar 5$-F1 system carried by the negative chirality spinors of the $SO(4)$ group acting
on the space transverse to the anti-5-brane ($b=-$ spinors)
becomes momentum $J$ along 
$\wt S^1$\cite{0503217,0708.1270}. Now the zero modes associated
with momentum excitation have $b=-$ and hence their angular momenta become
momenta along $\wt S^1$. Since we shall compute the partition function of the system weighted
by $e^{2\pi i v J}$, the trace over these zero modes will have an insertion of this factor
of $e^{2\pi i v J}$, preventing their contribution from vanishing. 
Hence we have 20 genuine zero modes
as required.

This analysis also tells us what excitations are allowed. First of all, if we put momentum on
the KK monopole background then the KK monopole momentum system itself breaks
16 supercharges, corresponding to
\be
\eps_L: \ (-,-,+),  \qquad 
\eps_R: \ (+,-,-), (-,-,+), (-,+,-)\, .
\ee
Among these the last one, corresponding to $\eps_R=(-,+,-)$, is a supercharge
that was unbroken by the KK monopole.
This leads to four extra zero modes, making the contribution to the index vanish. Hence
KK monopoles cannot have momentum excitations. 
This argument can be tested explicitly by allowing the 
KK monopole modes to
carry $\ell$ units of momentum along $S^1$, computing the trace of 
$(-1)^{2h} (2h)^{6}e^{2\pi i \ell\rho}$ over these states 
and showing that the resulting expression
is $\rho$ independent since the contribution from the bosonic and fermionic oscillators
cancel. We could get a non-trivial $\rho$ dependence if we had inserted more factors
of $2h$ into the trace, but we cannot afford it since that would make the other traces,
which are unaffected by the momentum on the KK monopole, vanish. This shows that
only those states of the KK monopole, which do not carry any momentum along $S^1$,
contribute to the index.

Next let us examine if NS anti-5-branes can have momentum excitations. We see that
this would break
\be
\eps_L: \ (-,-,+)\, ,\qquad
\eps_R: \ (-,+,-)\, ,
\ee
among the unbroken supersymmetries listed in \refb{e3.2}. 
The first of these has $b=-$. 
The associated zero modes carry $SU(2)_-$ quantum
number that eventually becomes momentum along $\wt S^1$, 
and the trace over them
does not vanish when we restrict the trace to be over fixed momentum along $\wt S^1$. 
The second set has $b=+$.
The associated zero modes do not carry $SU(2)_-$ quantum number and 
will make the trace vanish. 
Hence we cannot have momentum excitations on the NS anti-5-brane either.
Again this can be tested explicitly by allowing the modes of the NS anti-5-brane to
carry $\ell$ units of momentum along $S^1$, 
computing the trace of $(-1)^{2h} (2h)^2 e^{2\pi i \ell\rho}$ over these states and showing
that the result becomes $\rho$ independent.

Finally let us turn to the momentum carrying F1-brane. As discussed earlier, this carries 
four fermion zero modes. 
Therefore $s$ F1-branes of this type will have $4s$ fermion zero modes, making the index
vanish for $s>1$.
Hence it would appear that we can only have one such brane.
This assertion, however, fails when we have several  identical copies of this
system, -- due to (anti-)symmetrization the Hilbert space does not become the direct
product of $s$ copies of the Hilbert space of a single system. 
As a result there is incomplete cancellation and the contribution to
the index can be non-zero\cite{9903163,0803.3857}.
Let us denote the contribution to the index from a single F1-brane
carrying some number $w$ of winding along $S^1$, $\ell$ units of momentum along $S^1$ 
and $j$ of
momentum along $\wt S^1$
to be $(-1)^j N(w,\ell, j)$. 
Then $s$ identical copies of this system will give a 
contribution\cite{9903163,0803.3857}
\be \label{e3.6x}
(-1)^{sj}\, s\, N(w,\ell,j)\, ,
\ee
to the index. 

In order to study the consequence of this formula, we need to
first fix a convention of what we mean by $\ell$ units of momentum along $S^1$.
After the orbifolding the radius of $S^1$ becomes half of 
what it was in the parent type IIB
theory on $T^6$. We shall call $R$ the new radius and call $1/R$ 
one unit of momentum along $S^1$.
In this convention $\wt g$ even states carry integer units of momentum
along $S^1$ and $\wt g$ odd states carry integer + half unit of momentum along
$S^1$, so that the total wave-function remains unchanged under simultaneous
translation by $2\pi R$
along $S^1$ and the $\wt g$ action.
In this notation $n$, labelling the units of momentum along $S^1$, 
is an integer multiple of $1/2$.
Using \refb{e3.6x} we now see that
the total contribution to the index from such systems is given by
\be \label{eindexformpre}
  (-1)^J \, \sum_{s|Q_1,2n,J} \, s\, N(Q_1/s, n/s, J/s)\, .
\ee

The final factors that we need to discuss are the ground state degeneracies
of the KK monopole and the NS anti-5-brane. In our analysis we have assumed that 
they are both one, but this need not be the case.  We have argued in appendix \ref{sa} that
each of these has a ground state degeneracy of 2. Hence the total index is obtained
by multiplying \refb{eindexformpre} by a factor of 4:
\be \label{eindexform}
B_{10}(Q_1,n,J)= 
4\,(-1)^J\,   \sum_{s|Q_1,2n,J} \, s\, N(Q_1/s, n/s, J/s)\, .
\ee

\sectiono{Computation of $N(w,\ell, j)$} \label{sfrs}

\newcommand{\rt}{\wt\rho}
\newcommand{\st}{\wt\sigma}
\newcommand{\vth}{\vartheta}
\newcommand{\nt}{\wt n}

To compute $N$, we follow the general procedure outlined in \cite{0708.1270}.
Here we sketch the analysis.
Let us consider a superconformal field theory with target space as the
$T^4$ associated with the momentum lattice \refb{efirst}. This is the target space of the
world-sheet theory
of a F1-brane moving inside an NS anti-5-brane. 
We regard a string wound $w$ times along $S^1$ as a single long string whose
effective length  is  $w$ times the 
length of $S^1$. Such a string will carry momentum in units of
$1/w$ times the usual unit of momentum along $S^1$ and we can identify $(L_0-\bar L_0)$
as the momentum $\ell$ along $S^1$ multiplied by $w$. On the other hand the BPS condition
requires $\bar L_0$ to vanish and hence we must have $L_0=\ell w$. Also, since
each time the string winds around $S^1$ it is twisted by $\gt$, a $w$ times wound string will be
twisted by $w$ mod 2. This gives
\be\label{edefnlj}
N(w,\ell, j) ={1\over 2}\,  \sum_{s=0}^1 \,  e^{-2\pi i s\ell}\,  {\rm Tr}'_{RR; \wt g^r} \, [ \wt g^s (-1)^{F_L+F_R} \,
\delta_{L_0, \ell w} \, \delta_{F_L, j}
], \qquad r = w \ \hbox{mod} \ 2\, ,
\ee
where the trace is taken over the RR sector states of the CFT, twisted by $\wt g^r$, and
prime denotes removal of the $\psi_R$ zero modes and restriction to vanishing
$U(1)^4_R$ charge.  
$F_L$ and $F_R$ are twice the angular momenta of $SU(2)_- \times SU(2)_+\simeq SO(4)$
associated with the tangent space of the directions transverse to the five-brane
and the $\delta_{F_L, j}$ represents the
identification of  twice the angular momentum in the Cartan subalgebra of 
$SU(2)_-$ with the momentum along $\wt S^1$.
The sum over $s$ and the overall factor of $1/2$
implements the projection into states that are invariant under 
simultaneous action of $\gt$ and a unit translation along $S^1$.
The $(-1)^{F_L+F_R}$ represents the product of $(-1)^{2h}$ that we inserted into the
definition of the index and 
$(-1)^j$ that is explicitly present in the definition of $N$
above \refb{e3.6x}. 
The $(2h)^{10}$ factor is not visible in the trace in \refb{edefnlj}
since it is absorbed by various zero modes that have
been factored out of this sum.

In this theory we define\footnote{ Since we called left-movers anti-holomorphic,
and the excitations on the F1-brane are left-moving, we should have used $\bar z$, $\bar\tau$
and $\bar L_0$ instead of $z$, $\tau$ and $L_0$. But these are dummy variables, used to
extract the numbers $N(w,\ell,j)$, and we shall use holomorphic variables for simplicity.}
\begin{equation} \label{edeffr}
F^{(r,s)}(\tau,z)=\frac12\,{\rm Tr}'_{RR;\gt^r}\left[\gt^s(-1)^{F_L+F_R}e^{2\pi i\tau L_0}e^{2\pi i zF_L}\right] \, .
\ee
Since $F^{(r,s)}$ are twisted elliptic genera of the superconformal field
theory, they have an expansion of the form:
\be\label{e4.3}
 F^{(r,s)}(\tau,z)=\sum_{j\in \ZZ,\ m\in\ZZ/2}c^{(r,s)}(4m-j^2)\ e^{2\pi i m\tau}
e^{2\pi i j z}\, .
\end{equation}
Comparing \refb{edefnlj} and \refb{edeffr} we see that $N(w,\ell, j)$ are related to the Fourier
expansion coefficients of $F^{(r,s)}(\tau,z)$. The precise relation takes the form:
\begin{equation}\label{entilde}
 N(w,\ell ,j)=\sum_{s=0}^1 \, e^{-2\pi i s\ell} \,c^{(r,s)}(4\ell w-j^2)\, ,\qquad r=w\ {\rm mod}\ 2\, .
\end{equation}

It remains to calculate $F^{(r,s)}$. Explicit computation gives (see appendix \ref{sa})
\begin{eqnarray}\label{eseed}
&&   F^{(0,0)}=-\half\,\Theta_{D_4}(\tau)\,\phi_{-2,1}(\tau,z),\qquad
F^{(0,1)}=-\frac{2\,\vth_2(\tau,z)^2}{\vth_2(\tau)^2},\nonumber\\
&& {F^{(1,0)}=\frac{\vth_4(\tau,z)^2}{\vth_4(\tau)^2},\qquad
F^{(1,1)}=\frac{\vth_3(\tau,z)^2}{\vth_3(\tau)^2}\, ,}
\end{eqnarray}
where $\vt_i$ are Jacobi theta functions and 
\be 
\Theta_{D_4}(\tau)=\half(\vth_3(\tau)^4+\vth_4(\tau)^4)\, ,
\ee
\be \label{e4.7xx}
\phi_{-2,1}(\tau,z)=-\vth_1(\tau,z)^2/\eta(\tau)^6\, .
\ee

\sectiono{Asymptotic growth} \label{sasymp}

The growth of the coefficients $c^{(r,s)}(\Delta)$ for large $\Delta$ has been 
studied in appendix \ref{sb} with the results: 
\ben
&& c^{(0,0)}(\Delta) \simeq 
{1\over 4\Delta} (-1)^{j} \, e^{\pi\sqrt\Delta}, \qquad
c^{(1,0)}(\Delta) \simeq {1\over 8\Delta} (-1)^{j} \, e^{\pi\sqrt\Delta}\, , \nonumber \\
&& c^{(1,1)}(\Delta)   \simeq {1\over 8\Delta} (-1)^{j+2\ell} 
\, e^{\pi\sqrt\Delta}, \qquad c^{(0,1)}(\Delta) \simeq 0\, , \qquad \Delta =4\ell-j^2. 
\een 
Using these results we get the following results 
for large $4\ell w - j^2$. For $w$ even, we have
\be
N(w,\ell, j) =  c^{(0,0)} (4\ell w - j^2) + (-1)^{2 \ell} c^{(0,1)} (4\ell w - j^2) \simeq  (-1)^j \, {1\over 4(4\ell w-j^2)}
 e^{\pi \sqrt{4\ell w  -j^2}}\, .
\ee
On the other hand, for $w$ odd we have
\ben
N(w,\ell, j) &=&  (c^{(1,0)} + (-1)^{2\ell} c^{(1,1)})
\simeq {(-1)^j\over 8(4\ell w-j^2)}  e^{\pi \sqrt{4\ell w  -j^2}} (1+(-1)^{2\ell + 2\ell w})
\nonumber \\
&\simeq&    (-1)^{j} \, {1\over 4(4\ell w-j^2)}
 e^{\pi \sqrt{4\ell w  -j^2}}\,. 
\een
It now follows from \refb{eindexform} that for large $4Q_1n-J^2$,
\be\label{eIfin}
B_{10}(Q_1,n,J) \simeq  (4Q_1 n -J^2)^{-1} \, \exp[\pi\sqrt{4Q_1 n - J^2}]\, .
\ee

\sectiono{Black holes and duality frames} \label{sblack}

Following the convention of \cite{0708.1270}, we shall label a state by the electric and
magnetic charge vectors
\be
Q= \begin{pmatrix}n\cr n'\cr w\cr w'
\end{pmatrix}, \qquad  P = \begin{pmatrix} W\cr W'\cr N\cr N'
\end{pmatrix},
\ee
where $n,n',w,w'$ denote  respectively the momentum along $S^1$, momentum along $\wt S^1$, F1-string winding along $S^1$, and F1-string winding along $\wt S^1$, and
$W,W',N,N'$  denote
respectively 
the NS 5-brane\footnote{By an NS 5-brane along $T^4\times\widetilde S^1$ we mean the configuration whose unbroken supersymmetries satisfy $\Gamma^{046789}\epsilon_L=\epsilon_L$, $\Gamma^{046789}\epsilon_R=-\epsilon_R$, i.e. \eqref{egns5} with $x^5$ replaced by $x^4$. Acting on $\epsilon_L$ and $\epsilon_R$ we have $\Gamma^{056789}=\Gamma^{1234}$ but $\Gamma^{046789}=-\Gamma^{1235}$. Hence in terms of the chirality in the transverse directions the condition reads $\Gamma^{1235}\epsilon_L=-\epsilon_L$, $\Gamma^{1235}\epsilon_R=\epsilon_R$, with signs opposite to those in table \ref{tgamma}.} winding along $\wt S^1\times T^4$,
NS anti-5-brane winding along $S^1\times T^4$,
KK monopole
associated with $S^1$,
and KK monopole
associated with $\wt S^1$.\footnote{Our sign conventions differ somewhat from
those in \cite{0708.1270}.}
We define the inner product between charges using  
the metric
\be
L = \begin{pmatrix} 0 & I_2\cr I_2 & 0
\end{pmatrix}\, ,
\ee
where $I_2$ is the $2\times 2$ identity matrix. This gives
\be
Q^2 = 2(nw+n'w'), \qquad P^2 = 2 (NW + N'W'), \qquad
Q \cdot P = (nN + wW + n'N'+w'W')\, .
\ee

In this convention the charge vector we have considered corresponds to
\be\label{echargeone}
Q= \begin{pmatrix}n\cr J\cr Q_1\cr 0
\end{pmatrix}, \qquad  P = \begin{pmatrix} 0\cr 1\cr 0\cr 1
\end{pmatrix}\, .
\ee
Hence we get
\be
Q^2 = 2 Q_1 n, \qquad P^2 = 2, \qquad Q \cdot P = J\, .
\ee
For small $J$, such a system will have the horizon size in string scale given by $\sqrt{P^2}
\sim 1$ and the near horizon string coupling of order $(P^2/Q^2)^{1/4} \sim
(Q_1 n)^{-1/4}$\cite{2605.30417,2610.27073}. 
Hence for large $Q_1$, $n$,
the string loop corrections are small but $\alpha'$ corrections are of
order unity and we cannot reliably compute the index on the
macroscopic side.

To avoid this situation, we shall now use the conjectured
invariance of this theory under string-string
duality\cite{9508064}.\footnote{In type IIB language this symmetry is $S\,T_{6789}\,S^{-1}$, where
$S$ is the ten dimensional S-duality and $T_{6789}$ is the T-duality along $T^4$. In the conventions of appendix \ref{sgamma}, $T_{6789}$ acts on
$\eL$ as $-\Gamma^{6789}$.
\label{fo3}}
It leaves the canonical
six dimensional metric unchanged, and hence also the momenta and the KK monopole charges.
A fundamental string wound along $S^1$ becomes an NS 5-brane wrapped on $S^1\times T^4$.  On the charges the symmetry acts as
\be
w\to -W', \qquad W'\to -w, \qquad w'\to W, \qquad W\to w'\, ,
\ee
with $n$, $n'$, $N$ and $N'$ unchanged. This converts \refb{echargeone} 
to
\be\label{echargetwo}
Q= \begin{pmatrix}n\cr J\cr -1\cr 0
\end{pmatrix}, \qquad  P = \begin{pmatrix} 0\cr -Q_1\cr 0\cr 1
\end{pmatrix}\, .
\ee
This describes $Q_1$ NS 5-branes wrapped on $S^1\times T^4$, one anti-fundamental string wound
along $S^1$, momentum $n$ along $S^1$, momentum $J$ along $\wt S^1$ and the KK monopole. It is a
configuration of type II. It has
\be
Q^2 = -2n, \qquad P^2 = -2 Q_1, \qquad Q \cdot P=J\, .
\ee
Taking $Q_1$ and $n$ to be large, and $n\gg Q_1$, we can now ensure that the horizon size
measured in the string scale is of order $\sqrt{|P^2|}\sim \sqrt{Q_1}\gg 1$ and the string coupling
at the horizon is of order $(|P^2|/|Q^2|)^{1/4}\sim (Q_1/n)^{1/4}\ll 1$. Hence we can use semiclassical
supergravity to compute the log of the index. The leading Bekenstein-Hawking result is
\be
\pi\sqrt{Q^2 P^2 - (Q \cdot P)^2 }=\pi\sqrt{4 Q_1 n - J^2} \, ,
\ee
while the  logarithmic corrections take the form\cite{2610.27073},
\be
-  \ln (Q^2 P^2 ) \simeq
- \ln (4Q_1 n) \, ,
\ee
up to additive constants of order unity.
These are in perfect agreement with the logarithm of \refb{eIfin}.

Finally, one could ask if instead of having one unit of KK monopole and NS 5-brane,
it is possible to make them of the same order as the other charges. To this end we offer
the following observation. Let us 
start with a  type I
system with $K$ KK monopole, $-Q_5$ NS 5-branes, $Q_1$ F1-brane and
$n$ units of momentum along $S^1$, setting the momentum along $\wt S^1$ to be zero
for simplicity. 
We show in section \ref{sduality} that by a series of T-duality and the string-string
duality  transformation,
we can convert the
system we started with to a system with one 
KK monopole, $-1$ NS 5-brane,  $Q_1Q_5 K$ F1-brane and
$n$ units of momentum along $S^1$,   for which we already know the counting,
provided the following arithmetic conditions
are satisfied:
\be \label{efo4}
\gcd(Q_1, Q_5)=1, \qquad \gcd(K, Q_1Q_5)=1\, .
\ee
Hence we can choose $K, Q_5, Q_1, n$ to be of the same order, satisfying the arithmetic
conditions \refb{efo4}, to get a regular black hole for which all the non-zero charges are
of the same order, and for which we know the counting. The result is given by replacing
$\Delta$ by $4KQ_5Q_1n$ in the earlier formula.

\sectiono{Duality transformations from special to generic charges} \label{sduality}

In this section we shall construct the duality transformation that implements the
map described at the end of section \ref{sblack}. Let us denote by $(K,n, Q_1, -Q_5)$
the state with $K$ KK monopoles associated with $\wt S^1$, $n$ units of momentum
along $S^1$, $Q_1$ units of F1-brane along $S^1$ and $-Q_5$ units of NS 5-brane
charge along $T^4\times S^1$, with $K$, $n$, $Q_1$, $Q_5$ all positive and
satisfy:
\be \label{efo4new}
\gcd(Q_1, Q_5)=1, \qquad \gcd(K, Q_1Q_5)=1\, .
\ee
Then we have
three duality symmetries $\kappa$, $\sigma$, and $\tau$ that act as:
\ben \label{edefsigmatau}
\kappa &:& (K,n, Q_1, -Q_5) \to (-Q_5, n, Q_1, K), \nonumber \\
\sigma &:& (K,n, Q_1, -Q_5) \to (K, n, -Q_5, Q_1), \nonumber \\
\tau &:& (K,n, Q_1, -Q_5) \to (K,n, 1, -Q_1 Q_5) \, .
\een
$\kappa$ exchanges the first and fourth entries and $\sigma$ the third and fourth, whatever their signs.
Here $\sigma$ is the string-string duality transformation described in
footnote \ref{fo3}; it exchanges the F1-brane charge along $S^1$ with the
NS 5-brane charge along $T^4\times S^1$, and leaves the momentum along $S^1$
and the KK monopole charge unchanged.
Note that $\tau$ stands for a collection of transformations since for different $Q_1$, $Q_5$ we
need different transformations.
We shall describe the origin of $\kappa$ and $\tau$ shortly, but first we shall demonstrate
how we can use them to achieve the desired move. We have
\begin{align}
(K,n,Q_1,-Q_5)&\xrightarrow{\ \tau\ }(K,n,1,-Q_1Q_5)\xrightarrow{\ \kappa\ }(-Q_1Q_5,n,1,K)
\xrightarrow{\ \sigma\ }(-Q_1Q_5,n,K,1)\nonumber\\
&\xrightarrow{\ \kappa\ }(1,n,K,-Q_1Q_5)\xrightarrow{\ \tau\ }(1,n,1,-KQ_1Q_5)
\xrightarrow{\ \tau^{-1}\ }(1,n,KQ_1Q_5,-1)\, .
\end{align}
Note that the three $\tau$'s appearing above are different members of this
collection, labelled by the last two entries of the state on which they act:
the first is the one for the pair $(Q_1,-Q_5)$, the second is the one for the
pair $(K,-Q_1Q_5)$, and the last is the inverse of the one for the pair
$(KQ_1Q_5,-1)$.

This achieves the desired target. Thus our task now is to explain the origin of the
transformations $\kappa$ and $\tau$.

We begin with $\kappa$. 
$\kappa$ represents a combination of four transformations:
\begin{enumerate}
\item A T-duality transformation along $\wt S^1$. This corresponds to reflection
on one left-mover associated with the coordinate along $\wt S^1$ 
with no action on the right-movers.
\item A reflection along $S^1$. This corresponds to a reflection on one left-mover and
one right-mover.
\item An automorphism of $T^4$ that acts as a rotation of determinant one on the
left-movers and a reflection on one right-mover that keeps the lattice invariant.
\item Reversal of the signs of all the charges.
\end{enumerate}
At the end of the first three steps we have reflection on two left-movers and two
right-movers, with no reflection on the left-movers along $T^4$, and hence it is a
symmetry of the theory. The net effect of this is to exchange $K$ and $Q_5$ and
reverse the signs of $n$ and $Q_1$, taking $(K,n,Q_1,-Q_5)$ to $(Q_5,-n,-Q_1,-K)$.
The fourth step, which preserves the BPS nature of the state, restores the signs of
$n$ and $Q_1$ to their original values, and changes the KK monopole charge to $-Q_5$
and the five-brane charge to $K$. This is the $\kappa$ transformation given in
\refb{edefsigmatau}. 

The construction of the transformation $\tau$ is more complicated and we postpone this
to Appendix \ref{staudef}.

\sectiono{Type II states} \label{stypeii}

For counting states of the type II system, 
it is better to work with the partition functions
instead of the index.
If $B_{10}(Q_1, n, J)$ denotes the index for states carrying $Q_1$ units of 
anti-F1-brane charge,
$n$ units of momentum along $S^1$ and $J$ units of momentum along $\wt S^1$, then our goal
will be to compute the generating function
\be \label{edefZ}
Z(\rho,\sigma,v) =\sum_{n,Q_1,J} (-1)^{J+1}\, 
B_{10}(Q_1,n,J) \, e^{2\pi i (\rho n+\sigma Q_1+v J)}\, .
\ee

First we shall describe how the 20 zero modes arise in type II system and
what
conditions are imposed on the system in order to avoid appearance of additional zero modes.
First of all, the KK monopole breaks 12 supercharges as before and hence gives 
rise to 12 fermion zero modes, -- four from the left-moving sector and eight from 
the right-moving sector:
\ben \label{e3.1rep}
&& \hbox{unbroken}: \quad \eL:\ (+,+,+), \qquad \eR:\ (+,+,+), \quad (-,+,-)\, , \nonumber \\
&& \hbox{broken}: \quad \eL:\ (-,-,+), \qquad \eR:\ (+,-,-),\quad (-,-,+)\, .
\een
In flat space time the NS 5-brane 
preserves 12 supersymmetries and breaks 12 supersymmetries:
\ben\label{e3.2rep}
&& \hbox{unbroken}: \quad \eL:\ (+,+,+), \qquad \eR:\ (+,-,-),\quad (-,-,+)\, , \nonumber \\
&&  \hbox{broken}: \quad \eL:\ (-,-,+), \qquad \eR:\  (+,+,+), \quad  (-,+,-)\, .
\een
However, among the supersymmetries preserved by the KK monopole, the NS 5-brane
breaks only eight supersymmetries corresponding to
\be\label{e3.3rep}
\eR: \  (+,+,+), \quad (-,+,-) \, .
\ee
Hence these are genuine zero modes. The remaining four zero modes become
interacting in the presence of the KK monopole and combine with the NS 5-brane
center of mass degrees of freedom to give a supersymmetric quantum mechanics.
The supersymmetric states of this system carry momentum along $\wt S^1$,
producing a generating function~\cite[Eq.~(5.2.21)]{0708.1270}
\be \label{e3.11}
 - e^{-2\pi i v} (1 - e^{-2\pi i v})^{-2}\, .
\ee

Since we already have $12+8=20$ zero modes, we cannot afford to have more zero modes.
Hence the anti-F1 string and momenta along $S^1$ should not generate any further zero mode.
We can verify this as follows. Among the unbroken supersymmetries of the NS5-brane
listed in \refb{e3.2rep}, the anti-F1 string and momenta break the following supersymmetries:
\be
\eps_R:\  (+,-,-), \quad (-,-,+)\, .
\ee
Since both of these have $b=-$, these zero modes carry momenta along $\wt S^1$ and
the trace over these zero modes is prevented from vanishing by the insertion of the
$e^{2\pi i vJ}$ factor in the trace.

We shall now examine whether we can add momenta on the KK monopole and/or the
NS 5-brane. As before adding momentum on KK monopole will give rise to additional
zero modes and make the index vanish. So we cannot add momenta on the KK monopole.
This can be seen explicitly by allowing the KK monopole to carry $\ell$ units of
momentum along $S^1$, computing the trace of 
$(-1)^{2h} (2h)^{6} e^{2\pi i \ell\rho}$ and verifying that the result is $\rho$ independent.

Adding momentum on the NS 5-brane breaks the following supersymmetries that are
preserved by the NS 5-brane alone:
\be
\eR:\  (-,-,+)\, .
\ee
Since  it carries $b=-$,  the trace over these zero modes is prevented from vanishing
once we insert the $e^{2\pi i vJ}$ factor. Hence NS-5-branes can carry momentum and 
contribute to the partition function. We shall denote by $Z_\mathrm{NS5}$ this contribution to
the partition function.

Finally, since the anti-F1, momentum system has no zero modes contributing to vanishing trace,
we can have arbitrary number of these systems. This introduces an additional complication.  
Since the anti-F1-string can carry right-moving momentum $\lambda$
along the internal $T^4$ belonging to the
$D_4^*$ weight lattice without carrying any left-moving momenta,
we need to allow them to carry these quantum numbers. 
Strings with even winding $w$ along $S^1$ have $\lambda\in D_4$, since zero left-moving momentum restricts the lattice vector to the $\gt$-invariant sublattice, 
while strings with odd $w$ are in the $\gt$-twisted sector, where the left-moving 
$T^4$ coordinates have no zero modes and $\lambda$ can be any vector of $D_4^*$, 
as discussed above \refb{emult}. Even if we are eventually interested
in counting states carrying zero total momentum along the internal directions, this could
arise from cancellation between the charges carried by different anti-F1 strings. 
For this reason we
also introduce a chemical potential $u$ dual to $\lambda$.
Let us denote the contribution to the index from a single anti-F1-brane
carrying some number $w$ of winding along $S^1$, 
$\ell$ of momentum along $S^1$, 
$j$ of
momentum along $\wt S^1$ and momentum $\lambda$ along $T^4$
to be  $(-1)^j\wt N(w,\ell, j,\lambda)$.
As a result their contribution to the partition
function is
\be\label{eprodxx}
 Z_\mathrm{F1-p} =  \prod_{\substack{w\ge1,\, \ell\ge0,\, \ell\in \ZZ/2,\\ j,\, \lambda \in D_4^*}} (1 - e^{2\pi i (\ell\rho+w\sigma+vj+u \cdot \lambda)})^{-\wt N(w,\ell,j,\lambda)}\, .
\ee

Combining these results with the 2-fold 
ground state degeneracy for the KK monopole and the NS 5-brane as
discussed at the end of appendix \ref{sa},
we get the full generating function:
\be\label{ezfactor}
Z(\rho,\sigma,v, u) = 4 \, 
e^{-2\pi i v} (1 - e^{-2\pi i v})^{-2} \times Z_\mathrm{NS5} \times Z_\mathrm{F1-p}\, .
\ee
$Z_\mathrm{NS5}$ is given in \refb{ezns5}. Note that the minus sign in \refb{e3.11} has cancelled the extra minus sign
in the definition of $Z$ given in \refb{edefZ}. $(-1)^J$ is taken care of by the $(-1)^j$ 
factor in the definition of $\wt N$ given above \refb{eprodxx}.

We shall now state the results of the computation, postponing the details of the computation
to appendix \ref{scaseii}. 
We define $\wt c$ via the relation
\be
\phi_{-2,1}(\tau,z)=\sum_{m,j}\wt c(4m-j^2)\, e^{2\pi i m\tau}e^{2\pi i jz}\, ,
\end{equation}
where $\phi_{-2,1}$ has been defined in \refb{e4.7xx}.
In terms of this, we have 
\begin{equation}
\wt N (w,\ell ,j, \lambda)=2\,\eta_{w,\ell, \lambda}\,\wt 
c(4\ell w-j^2-2\lambda^2), \qquad \lambda\in D_4^*\, ,
\end{equation}
where 
\be
\eta_{w,\ell,\lambda}= \begin{cases} 1 \ \hbox{if $w$ and $2\ell$ are both even and $\lambda\in D_4$}, \\
0 \ \hbox{if $w$ is even and $\lambda\not \in D_4$}, \\
0 \ \hbox{if $w$ is odd and $\lambda^2 \ne 2\ell$ mod 2}, \\
-1 \ \hbox{otherwise.}
\end{cases} 
\ee
Then
\begin{equation}\label{eprod}
Z(\rho,\sigma,v,u)= 4\, e^{-2\pi i v}\prod_{
\substack{w,\ell\ge0, \ell\in \ZZ/2,j, \\  \lambda \in D_4^*,   j< 0 \ 
{\rm for}\ w=\ell=0}}
\Big(1-e^{2\pi i(w\sigma +\ell \rho+j v+\lambda\cdot u)}\Big)^{-\wt N(w,\ell,j,\lambda)}\, .
\end{equation}
The factor with $w=\ell=0$  gives $(1 - e^{-2\pi i v})^{-2}$. The factors
with $w=0$, $\ell>0$ give $Z_\mathrm{NS5}$.

To count states with zero lattice momentum we have to expand this in powers of
$e^{2\pi i \lambda \cdot u}$ and pick the coefficient of the $u$ independent term, 
which gives $Z(\rho,\sigma,v)$ defined in \refb{edefZ}.
Explicit computation shows that the result for 
low charges agrees with the corresponding
counting for type I states with the same value of $Q_1,n,J$. This is compatible with the
duality symmetry described in section \ref{sduality}  since 
the string string
duality described in footnote \ref{fo3} 
takes a type I state with 1 NS anti-5-brane and $Q_1$ F1-brane to a type II state
with $Q_1$ NS 5-brane and one F1-anti-brane, and we need the more general duality
described in section \ref{sduality} 
to convert this to a system with one NS 5-brane and 
$Q_1$ anti-F1-brane. Since the only part of the duality transformation that is
a conjecture is the string string duality, 
our result can be taken as a test of the string string
duality conjecture.

\bigskip

\paragraph{Acknowledgments.}
P.P. is supported by UKRI Future Leaders Fellowship ``The materials approach to quantum spacetime'' under reference UKRI12474 (formerly MR/X034453/1).
The work of A.S. was supported by the Department of Atomic Energy, Government of India, under project no.~RTI4019 and by the ICTS-Infosys Madhava Chair Professorship. P.P. and 
S.K.S. thank Victor Godet for useful discussions during the early stages of this project. 
O.S.\ is supported by the SONATA BIS grant 2023/50/E/ST2/00231 from the Polish National Science Centre and acknowledges his debt to the people of Poland for their steady and generous support of research in basic sciences.
A.V.~is grateful to Guillaume Bossard and Suresh Govindarajan for many discussions on related topics over the years. A.V.~also thanks Yashonidhi Pandey for help with appendix \ref{staudef}.

\paragraph{Statement on AI use.} The arguments presented in this paper were developed with assistance from AI tool  Claude.
The manuscript was written by the authors,  who take full responsibility for any errors.

\appendix

\sectiono{Gamma matrix description of the supersymmetries} \label{sgamma}

In this appendix we express the labels $(a,b,c)$ introduced in section \ref{ssystem},
and the conditions listed in table \ref{t1},
in terms of ten dimensional gamma matrices. This also makes explicit which signs are
matters of convention.

We denote by $x^0$ the time coordinate, by $x^1,x^2,x^3$ the non-compact spatial
coordinates, by $x^4$ the coordinate along $\wt S^1$, by $x^5$ the coordinate along $S^1$
and by $x^6,\cdots,x^9$ the coordinates along $T^4$.
Let $\Gamma^M$ be the ten dimensional gamma matrices satisfying
\be \label{egcliff}
\{\Gamma^M,\Gamma^N\}=2\,\eta^{MN}, \qquad \eta={\rm diag}(-1,1,\cdots,1)\, ,
\ee
and let $\Gamma^{M_1\cdots M_k}$ denote the product $\Gamma^{M_1}\cdots\Gamma^{M_k}$
for distinct $M_1,\cdots, M_k$. The chirality matrix is
\be
\Gamma \equiv \Gamma^{0123456789}, \qquad \Gamma^2=1\, .
\ee
In type IIB string theory $\eL$ and $\eR$ are Majorana-Weyl spinors of the same chirality,
which we take to be
\be \label{egchir}
\Gamma\,\eL=\eL, \qquad \Gamma\,\eR=\eR\, .
\ee
The three matrices
\be \label{egabc}
\Gamma^{05}, \qquad \Gamma^{1234}, \qquad \Gamma^{6789}\, ,
\ee
square to the identity matrix, commute with each other and with $\Gamma$, and satisfy
\be \label{egprod}
\Gamma^{05}\,\Gamma^{1234}\,\Gamma^{6789} = \Gamma\, .
\ee
We define $a$, $b$ and $c$ to be the eigenvalues of the three matrices in \refb{egabc}:
\be \label{egdef}
\Gamma^{05}\,\epsilon = a\, \epsilon, \qquad \Gamma^{1234}\,\epsilon = b\,\epsilon, \qquad
\Gamma^{6789}\,\epsilon = c\,\epsilon\, .
\ee
Eqs.\refb{egchir} and \refb{egprod} then give $abc=+$ for both $\eL$ and $\eR$. 

We use the convention in which a
string carrying $n$ units of momentum and $w$ units of winding along $S^1$ has
\be \label{egplpr}
p_L = {n\over R} - {w R\over \alpha'}, \qquad p_R = {n\over R}+{wR\over\alpha'}\, ,
\ee
where $R$ is the radius of $S^1$. Unbroken supersymmetries of the left sector require the energy $E$ to be
equal to $|p_L|$, and the unbroken ones then have $a$ equal
to the sign of $p_L$. Similarly, unbroken supersymmetries
of the right sector require $E=|p_R|$. This gives the following results.
\begin{itemize}
\item {\bf Momentum} ($w=0$, $n>0$): $E=p_L=p_R$. The unbroken supersymmetries have $a=+$ for
$\eL$ and $a=+$ for $\eR$.
\item {\bf Fundamental string} ($n=0$, $w>0$): $E=p_R=-p_L$. The unbroken supersymmetries
have $a=-$ for $\eL$ and $a=+$ for $\eR$. For the anti-fundamental string ($w<0$) the two signs
are reversed.
\item For $n>0$, $w>0$ we have $p_R>|p_L|$, and hence $E\ge p_R>|p_L|$. All the supersymmetries of
the left sector are broken. The state is supersymmetric only if $E=p_R$, {\it i.e.} if the right-movers
on the string are in their ground state. In this case the components of $\eR$ with $a=+$
are unbroken. This is the string-momentum system
of type I, and $\bar L_0=0$ is the condition  used in section \ref{sfrs}.
\item For $n>0$, $w<0$ we have $p_L>|p_R|$, and hence $E\ge p_L>|p_R|$. All the supersymmetries of
the right sector are broken. The state is supersymmetric only if $E=p_L$. In this case the components of $\eL$ with $a=+$ are unbroken.
This is the string-momentum system of type II.

\end{itemize}

The unbroken supersymmetries of the Kaluza-Klein monopole satisfy
\be \label{egkk}
\Gamma^{056789}\,\eL = \eL, \qquad \Gamma^{056789}\,\eR = \eR\, ,
\ee
and those of the NS 5-brane satisfy
\be \label{egns5}
\Gamma^{056789}\,\eL = \eL, \qquad \Gamma^{056789}\,\eR = -\eR\, .
\ee
In each case there is a second solution for which the signs of the right
hand sides are reversed. By convention we call the solutions satisfying
\refb{egkk} and \refb{egns5} the monopole and the 5-brane, and the solutions
with the reversed signs the anti-monopole and the anti 5-brane.

Using \refb{egchir} and \refb{egprod} we get
\be \label{egwv}
\Gamma^{1234}\,\epsilon = \Gamma^{05}\,\Gamma^{6789}\,\epsilon = \Gamma^{056789}\,\epsilon\, ,
\ee
for $\epsilon=\eL$ or $\eR$.
Therefore a condition on $b$ is the same as the more familiar condition
$\Gamma^{056789}\epsilon=\pm\epsilon$, involving the product of the gamma matrices along the world-volume. The results are summarized in table \ref{tgamma}.

\begin{table}[ht]
\begin{center}
\begin{tabular}{lll}
\toprule
Constituent & Condition on $\eL$ & Condition on $\eR$\\
\midrule
Kaluza-Klein monopole & $\Gamma^{1234}\eL=\eL$ & $\Gamma^{1234}\eR=\eR$\\
NS 5-brane along $T^4\times S^1$ & $\Gamma^{1234}\eL=\eL$ & $\Gamma^{1234}\eR=-\eR$\\
fundamental string along $S^1$ & $\Gamma^{05}\eL=-\eL$ & $\Gamma^{05}\eR=\eR$\\
momentum along $S^1$ & $\Gamma^{05}\eL=\eL$ & $\Gamma^{05}\eR=\eR$\\
\bottomrule
\end{tabular}
\end{center}
\caption{The conditions of table \ref{t1} written in terms of gamma matrices. Reversing the orientation
of a constituent reverses the sign of the right hand side in both columns. \label{tgamma}}
\end{table}

The transformation $\gt$ changes the sign of the left-moving parts of $X^6,\cdots, X^9$. This is a
rotation by $\pi$ in the 6-7 plane and a rotation by $\pi$ in the 8-9 plane, acting only on the
left-movers. Since $(\Gamma^{67})^2=-1$, a rotation by an angle $\theta$ in the 6-7 plane acts on a spinor
as $\exp(\theta\,\Gamma^{67}/2)=\cos(\theta/2)+\Gamma^{67}\sin(\theta/2)$. Therefore
\be \label{eggt}
\gt:\quad \eL \to \Gamma^{67}\,\Gamma^{89}\,\eL = \Gamma^{6789}\,\eL, \qquad \eR\to \eR\, .
\ee
The $\gt$ invariant components of $\eL$ are those with $c=+$. Together with $abc=+$ this
gives \refb{e1.1}. If instead we take the rotation angles to be $\pi$ and $-\pi$, then $\gt$ acts on $\eL$
as $-\Gamma^{6789}$ and we keep the components with $c=-$.

The configuration with monopole, anti 5-brane, anti-fundamental string and negative
momentum is 1/6 BPS, but it is neither of type I nor of type II. 
It is related to a configuration of type I by the first three of the four 
transformations used to construct $\kappa$ towards the end of section \ref{sduality}.

\sectiono{Binding of the fundamental string to the five-brane} \label{sbind}

The analysis of section \ref{sfrs} is based on the world-sheet theory of fundamental
strings moving inside the five-brane. This requires that the strings
are bound to the five-brane. When all the RR background fields vanish this is not the
case. The same situation arises in the D1-D5 system. The D1-D5 system becomes genuinely  bound by switching on a constant NS-NS 2-form field
along $T^4$\cite{0708.1270, 9910194, 9903224, 9905064}. 
The string - five-brane system is related to
the D1-D5 system by S-duality, and under this duality the NS-NS 2-form field is
mapped to the RR 2-form field. Therefore for the string - five-brane system the field
that produces the binding is the RR 2-form field along $T^4$. Now we describe the supergravity solution that represents the bound state,
identify the components of the RR 2-form field that produce the binding, and show that
for the configurations of type I and type II these are the components
that are invariant under $\gt$.

We use the coordinates and the gamma matrix conventions of appendix \ref{sgamma}. We  take the space transverse to the 5-brane
to be $\RRR^4$ with coordinates $x^m$, $1\le m\le 4$. We denote by $x^i$, $6\le i\le 9$
the coordinates of $T^4$, and define
\be
t=x^0, \qquad y=x^5, \qquad r^2 = x^m x^m\, .
\ee

We work with the string metric $G_{MN}$, the dilaton $\Phi$, the NS-NS 2-form field $B$ and
the RR 2-form and 4-form fields $C_2$, $C_4$. The RR scalar vanishes in all the solutions
that we shall consider. The field strengths are
\be \label{ebfs}
H=dB, \qquad F_3=dC_2, \qquad F_5 = dC_4 -\half\, C_2\wedge H + \half\, B\wedge F_3\, ,
\ee
and $F_5$ satisfies
\be \label{ebsd}
F_{M_1\cdots M_5} = {1\over 5!}\, \sqrt{-\det G}\ \epsilon_{M_1\cdots M_5 N_1\cdots N_5}\,
F^{N_1\cdots N_5}, \qquad \epsilon_{0123456789}=1\, .
\ee
We fix the sign of $B$ by demanding that the fundamental string, {\it i.e.} the string
with $w>0$ in (\ref{egplpr}), is described by the solution
\ben \label{ebf1}
ds^2 &=& f_1^{-1} (-dt^2+dy^2) + dx^m dx^m + dx^i dx^i, \nonumber \\
e^{2\Phi} &=& g_s^2\, f_1^{-1}, \qquad B = \left(1-f_1^{-1}\right) dt\wedge dy, \qquad
f_1 = 1+{r_1^2\over r^2}\, ,
\een
where the strings have been smeared over $T^4$. The anti-fundamental string
is obtained by changing the sign of $B$.

Let $\tau_1,\tau_2,\tau_3$ be the Pauli matrices acting on the pair $(\eL,\eR)$.
For vanishing RR scalar the supersymmetry transformation laws of the gravitino
and the dilatino are~\cite{0103233}\footnote{These are eqs.~(2.17) of \cite{0103233} after the field strengths
$G^{(7)}$ and $G^{(9)}$ are eliminated with the help of the duality
relations (2.16) of that paper. Our $\eL$, $\eR$, $F_3$, $F_5$ are
$\epsilon^1$, $\epsilon^2$, $G^{(3)}$, $G^{(5)}$ there, and our $C_4$ is
$C^{(4)}-\half B\wedge C_2$.}
\ben \label{ebsusy}
\delta\psi_M &=& \bigg[\nabla_M - {1\over 8}\, H_{MNP}\Gamma^{NP}\,\tau_3
+ {e^{\Phi}\over 8} \Big( {1\over 3!} F_{NPQ}\Gamma^{NPQ}\tau_1
+ {1\over 2\cdot 5!} F_{N_1\cdots N_5}\Gamma^{N_1\cdots N_5} i\tau_2\Big)\Gamma_M\bigg]\!
\begin{pmatrix}\eL\cr \eR\end{pmatrix}, \nonumber \\
\delta\lambda &=& \bigg[\Gamma^M\partial_M\Phi - {1\over 12}\, H_{MNP}\Gamma^{MNP}\,\tau_3
- {e^{\Phi}\over 12}\, F_{MNP}\Gamma^{MNP}\,\tau_1\bigg]
\begin{pmatrix}\eL\cr \eR\end{pmatrix}\, .
\een
The terms involving $H$ come with opposite signs for $\eL$ and $\eR$. Which of the two
carries the minus sign is tied to the convention (\ref{egplpr}). Indeed, using \refb{ebsusy}
one finds that the solution \refb{ebf1} preserves the supersymmetries with
\be
\Gamma^{05}\eL=-\eL, \qquad \Gamma^{05}\eR=\eR\, ,
\ee
in agreement with table \ref{t1}.

The five-brane along $T^4\times S^1$ is described by
\ben \label{ebns5}
ds^2 &=& -dt^2+dy^2 + f_5\, dx^m dx^m + dx^i dx^i, \nonumber \\
e^{2\Phi} &=& g_s^2\, f_5, \qquad H = \mp\, 2\, r_5^2\ \epsilon_3,
\qquad f_5 = 1+{r_5^2\over r^2}\, ,
\een
where $\epsilon_3$ is the volume form of the unit 3-sphere surrounding the five-brane,
with orientation fixed by $dr\wedge r^3\epsilon_3=dx^1\wedge dx^2\wedge dx^3\wedge dx^4$.
For the upper sign the supersymmetries preserved by \refb{ebns5} satisfy
$\Gamma^{1234}\eL=\eL$ and $\Gamma^{1234}\eR=-\eR$. According to table \ref{t1}\ this is the
five-brane. For the lower sign we get $\Gamma^{1234}\eL=-\eL$ and $\Gamma^{1234}\eR=\eR$.
This is the anti five-brane.

We now consider the string - five-brane system that appears in the configurations of type I:
fundamental strings and anti five-branes. Let $\beta$ be an angle, and
\be
Z = \sin^2\beta\, f_1+\cos^2\beta\, f_5, \qquad
\omega = dx^6\wedge dx^8+dx^7\wedge dx^9\, .
\ee
Then the following is a solution of the supergravity equations, obtained from the solution of \cite{9910194}
for the D1-D5 system by an S-duality transformation:
\ben \label{ebsol}
ds^2 &=& Z \left[ {-dt^2+dy^2\over f_1 f_5} + dx^m dx^m\right] + dx^i dx^i, \qquad
e^{2\Phi} = g_s^2\, {Z^2\over f_1 f_5}\, , \nonumber \\
H &=& d\left[\cos^2\beta \left(1-f_1^{-1}\right) - \sin^2\beta\left(1-f_5^{-1}\right)\right]
\wedge dt\wedge dy + 2 \left(\cos^2\beta\, r_5^2 - \sin^2\beta\, r_1^2\right)\epsilon_3\, ,
\nonumber \\
C_2 &=& \left[\gamma + {\sin\beta\cos\beta\over g_s}\ {f_1-f_5\over Z}\right]\omega\, ,
\nonumber \\
F_5 &=& -{\sin\beta\cos\beta\over g_s\, Z}\,
\Big[ d\ln(f_1 f_5)\wedge dt\wedge dy + 2\left(r_1^2 f_5+r_5^2 f_1\right)\epsilon_3\Big]
\wedge\omega\, .
\een
For $\beta=0$ this reduces to the superposition of \refb{ebf1} and the anti
5-brane solution \refb{ebns5}. The constant $\gamma$ is the asymptotic value of the
RR 2-form field. This is the modulus that we are switching on.

The parameters $r_1$, $r_5$ and $\beta$ are determined by the number $Q_1$ of fundamental strings, the number $Q_5$ of
anti 5-branes and the modulus $\gamma$. The flux of $H$ through the 3-sphere gives the
first equation below. The requirement that there are no D3-branes gives the second equation, and
the number of fundamental strings gives the third equation:
\ben \label{ebch}
&& \alpha' Q_5 = \cos^2\beta\, r_5^2-\sin^2\beta\, r_1^2, \qquad
g_s\gamma = \sin\beta\cos\beta\ {r_1^2+r_5^2\over \alpha' Q_5}, \nonumber \\
&& {g_s^2\alpha'\over v_4}\, Q_1 = \cos^2\beta\, r_1^2-\sin^2\beta\, r_5^2
+ g_s^2\gamma^2\, \alpha' Q_5\, 
\een
where the volume of the $T^4$ is $(2\pi)^4 \alpha'^2 v_4$.
The six dimensional Einstein metric gives the tension of the solution, regarded as a string in six dimensions, to be
\be \label{ebten}
{\cal T} = {v_4\over g_s^2\alpha'}\, \left(r_1^2+r_5^2\right) T, \qquad T={1\over 2\pi\alpha'}\, .
\ee
Eliminating $r_1$, $r_5$ and $\beta$ with the help of \refb{ebch} we get
\ben \label{ebtri}
&& {\cal T} = \sqrt{T_1^2+T_5^2+2\, T_1 T_5 \cos 2\theta}\, , \nonumber \\
&& T_1 = Q_1 T, \qquad T_5 = {v_4\, Q_5\over g_s^2}\left(1+g_s^2\gamma^2\right) T, \qquad
\tan\theta = g_s\gamma\, .
\een
Here $T_1$ is the tension of $Q_1$ fundamental strings, and $T_5$ is the tension of $Q_5$
anti 5-branes wrapped on $T^4$ in the presence of the RR 2-form field. The latter is obtained by
setting $r_1=0$ in \refb{ebsol}. Eq.\refb{ebtri} shows that
\be
T_1+T_5-{\cal T} \ge 0\, ,
\ee
and that the equality holds only for $\gamma=0$. Therefore for $\gamma\ne 0$ the mass of
the system is strictly less than the sum of the masses of its constituents, and the
strings cannot be separated from the five-brane.

For the string - five-brane system that appears in the configurations of type II, anti-fundamental
strings and 5-branes, the solution is obtained from \refb{ebsol} by reversing
the signs of $B$ and $F_5$, keeping $C_2$ unchanged.

The 2-form $\omega$ satisfies $*\omega=-\omega$, where $*$ denotes the Hodge dual on $T^4$
with $\epsilon_{6789}=1$.  A self-dual RR 2-form
background does not bind these systems. The corresponding solutions are also contained in the
family of solutions of \cite{9910194}.

We now determine how $\gt$ acts on the RR 2-form field along $T^4$. According
to appendix \ref{sgamma}, $\gt$ acts on $\eL$ as multiplication by $\Gamma^{6789}$ and leaves
$\eR$ unchanged. RR fields carry one spinor index from each sector. If we collect the
RR field strengths into the matrix
\be
{\cal F} = \sum_k {1\over k!}\, F_{M_1\cdots M_k}\Gamma^{M_1\cdots M_k}\, ,
\ee
then it follows from the structure of \refb{ebsusy} that $\gt$ acts as
\be \label{ebgt}
\gt: \quad {\cal F}\to \Gamma^{6789}\, {\cal F}\, .
\ee
Indeed \refb{ebsusy} is covariant under \refb{ebgt}, $\eL\to\Gamma^{6789}\eL$ and
$\eR\to\eR$, if we take into account that the gravitino associated with $\eR$ carries a vector
index from the left sector and hence changes sign when this index is along $T^4$. Using
$\Gamma^{6789}\Gamma^{67}=-\Gamma^{89}$, $\Gamma^{6789}\Gamma^{68}=\Gamma^{79}$ and
$\Gamma^{6789}\Gamma^{69}=-\Gamma^{78}$, the $\gt$ invariant components of the RR 2-form field
along $T^4$ are therefore
\be \label{ebinv}
C_{67}-C_{89}, \qquad C_{68}+C_{79}, \qquad C_{69}-C_{78}\, .
\ee
These are the anti-self-dual components. We conclude that the RR 2-form
field that binds the fundamental strings to the anti five-brane in the configurations of
type I, and the anti-fundamental strings to the 5-brane in the configurations of type II,
is invariant under $\gt$. In the solution \refb{ebsol} the metric
along $T^4$ is constant, $C_2$ is proportional to $\omega$, and $F_5$ is the product of
$\omega$ and a 3-form in the six non-compact directions. Hence all the fields that are
switched on are invariant under $\gt$, and \refb{ebsol} is a solution in the
${\cal N}=6$ theory.

\sectiono{Computation of $F^{(r,s)}$} \label{sa}

In this appendix we shall compute the functions $F^{(r,s)}$ appearing in section \ref{sfrs}.
The CFT under consideration has four free scalars and four free fermions. The right-movers are
kept at their ground state since this is a supersymmetric sector and we have the insertion of
$(-1)^{F_R}$. Hence we shall focus on the left movers. A related CFT, obtained from the world-volume fields of an NS 5-brane wrapped on $T^4$, was also discussed in
\cite{1106.1318} for $N=4$ supersymmetric type II orbifolds.

The four bosons correspond to motion of the F1-string along $T^4$. Their left-moving parts are odd under $\widetilde g$, and they do not carry any $SU(2)_-$ quantum number. 
To determine the quantum numbers of the fermions, we note that
they are the goldstinos corresponding 
to the supersymmetries of the original $N=8$ theory that are broken by the F1-brane
in the presence of the NS anti-5-brane. We see from table \ref{t1} that these correspond to
the spinors $\eps_L:(+,-,-)$ and $\eps_R:(-,+,-)$. Eq.~\refb{e1.1} now shows that $\eps_L$ is
odd under $\wt g$ and $\eps_R$ is even under $\wt g$. Since the right-movers are kept in their
ground state, our interest will be on the left movers which are odd under $\wt g$ and carry
$SU(2)_-$ quantum numbers.

Let us define
\be
q=e^{2\pi i\tau}, \qquad y = e^{2\pi i z}\, .
\ee
We begin with $F^{(0,0)}$. The four free bosons do not carry any $J$ charge  
and give a contribution
\be
\prod_{n=1}^\infty (1-q^n)^{-4}  \, \Theta_{D_4}(\tau)\, ,
\ee
where the first factor comes from the oscillators and the second factor comes from the
sum over left-moving momenta taking values on the $D_4$ root lattice.
On the other hand the four free fermions  carry $SU(2)_-$ angular momenta 
$\pm 1/2$. This translates to $\pm 1$ unit of momentum along $\wt S^1$.
Hence they contribute
\be
\{(-y)^{1/2}+(-y)^{-1/2}\}^2  \,  \prod_{n=1}^\infty (1-y q^n)^2 (1 - y^{-1} q^n)^2 \, ,
\ee
where the first factor comes from the zero modes of these fermions. The sign can be understood as
follows. Since fermion zero modes carry $F_L$ eigenvalue $\pm 1$, 
quantization of each
pair gives rise to a pair of states with $F_L$ quantum number $\pm 1/2$. 
Hence their contribution to the trace over $(-1)^{F_L+F_R} e^{2\pi i z F_L}$ will
be $(-y)^{1/2} + (-y)^{-1/2}$. Two such pairs give a contribution of $\{(-y)^{1/2}+(-y)^{-1/2}\}^2$.
Hence the net contribution is
\ben \label{ea.4}
F^{(0,0)} &=& {1\over 2}  \Theta_{D_4}(\tau) \,  \{2 - y - y^{-1}\} \, 
\prod_{n=1}^\infty \{(1-y q^n)^2 (1 - y^{-1} q^n)^2 (1-q^n)^{-4}\} \nonumber \\
& = &  {1\over 2}\,
\Theta_{D_4}(\tau) \, \vt_1(\tau, z)^2 / \eta(\tau)^6\, .
\een
This agrees with \refb{eseed}.

For later use, it will be instructive to reexamine the sign of the zero mode contribution.
For this we note that $(-1)^{F_L}$ can be regarded as $-I_2$ of $SU(2)_-$ where $I_2$
is the $2\times 2$ identity matrix. The powers of $y$ show that we have two states with
$J_{3L}=\pm1/2$ and two states in $J_{3L}=0$ state. The former must be doublets of
$SU(2)_-$ and hence carry $(-1)^{F_L}=-1$ while the latter must be singlets of
$SU(2)_-$ carrying $(-1)^{F_L}=1$. This explains the signs of various terms in the zero
mode contribution.

To compute $F^{(0,1)}$ we note that 
only $p_L=0$ states contribute since the action of $\gt$ changes the sign of $p_L$
and hence it does not contribute to the trace. Hence $F^{(0,1)}$ 
is independent of the lattice and receives only oscillator contribution. Since all the four
scalars and fermions pick a minus sign under $\gt$, we get
\be \label{eC.5}
 F^{(0,1)} =- {1\over 2} \, (y^{1/2}+y^{-1/2})^2 \, 
\prod_{n=1}^\infty \{ (1+ y q^n)^2 (1 + y^{-1} q^n)^2(1+q^n)^{-4}\} 
=-\frac{2\,\vth_2(\tau,z)^2}{\vth_2(\tau)^2}\, .
\ee
The fermion zero mode contribution can be understood as follows.
For this we note that $\wt g$ is the $-I_2$ element of an $\wt {SU(2)}$ subgroup of the tangent
space group of $T^4$, and the zero modes carrying $\wt g=-1$
are in the doublet representation of this
group. Upon quantization, the four states must again decompose into a doublet and two singlets
of $\wt {SU(2)}$. The only consistent assignment is that the doublets of $SU(2)_-$ 
are singlets
of $\wt {SU(2)}$ and the singlets of $SU(2)_-$ are doublets
of $\wt {SU(2)}$. Hence all the states are odd under $(-1)^{F_L}\wt g$, explaining the minus
sign in \refb{eC.5}.
\refb{eC.5} agrees with  \refb{eseed}.

The contribution to $F^{(1,0)}$ comes from twisted scalars and fermions. Hence all the zero
modes are absent and there is no lattice sum. Furthermore the integer powers of $q$ are
replaced by integer + half powers. 
We also need the ground state degeneracy 
that turns out to be 2 and cancels the 
half in \refb{edeffr}. To see this, note that 
the $\gt$ invariant sublattice is $I=D_4$ (on the side on which $\gt$ does not act) and the
anti-invariant sublattice is $D_4$ on the other side. In the $\gt$-twisted sector the
momenta on the invariant side lie in $D_4^*$, and the ground state has 
degeneracy\cite{Narain:1986qm,Narain:1990mw}
\begin{equation}\label{emult}
\sqrt{\det(1-\gt)\big/|I^*/I|}=\sqrt{16/4}=2\, .
\end{equation}
This gives
\be \label{eexpf10}
F^{(1,0)} =
\prod_{n=0}^\infty \{ (1- y q^{(2n+1)/2})^2 (1 - y^{-1} q^{(2n+1)/2})^2(1- q^{(2n+1)/2})^{-4}\} 
=\frac{\vth_4(\tau,z)^2}{\vth_4(\tau)^2}\, .
\ee
The overall  sign  is fixed by the fact that since the ground state does not carry any power of
$y$, it must have $(-1)^{F_L}=1$.

Finally, the contribution to $F^{(1,1)}$ comes from twisted scalars and fermions
together with a $\gt$ insertion in the trace. This gives
\be\label{ea.8}
F^{(1,1)} =
\prod_{n=0}^\infty \{ (1+ y q^{(2n+1)/2})^2 (1 + y^{-1} q^{(2n+1)/2})^2(1+ q^{(2n+1)/2})^{-4}\} 
=\frac{\vth_3(\tau,z)^2}{\vth_3(\tau)^2}\, ,
\ee
where we have used the fact that the twisted sector ground states carry no fermion zero modes and are singlets of $\wt {SU(2)}$.

We can use \refb{emult} to find the ground state degeneracy of the NS 5-brane and
the KK monopole. For this note
that under the string string duality mentioned in footnote \ref{fo3}, an NS anti-5-brane
along $T^4\times S^1$ is
mapped to an anti-F1-brane along $S^1$. Since the latter has 2-fold degenerate 
ground state according to \refb{emult}, the NS anti-5-brane 
along $T^4\times S^1$ must also have a 2-fold degenerate ground state. 
In the same way, the NS 5-brane along $T^4\times S^1$ is mapped to an F1-brane along $S^1$, and must also have a 2-fold degenerate ground state. 
Furthermore,
the KK monopole associated with $\wt S^1$ is 
related to an NS 5-brane wrapped on  
$T^4\times S^1$ by T-duality transformation along $\wt S^1$. 
Hence the KK monopole
must also have a 2-fold degenerate ground state. These results had been used in 
\refb{eindexform} and \refb{ezfactor}.

\sectiono{Asymptotics of $c^{(r,s)}$} \label{sb}

\def\pbar{\bar p}

In this appendix we  shall compute the behaviour of $c^{(r,s)}(\Delta)$ for large $\Delta$.
Inverting \refb{e4.3} we get
\ben\label{efourier}
c^{(r,s)}(4n-j^2) &=& {1\over M}\int_{0}^{M} d\tau_1 \int_{0}^{1} dz\;
e^{-2\pi i (n\tau + j z)}\, F^{(r,s)}(\tau,z)\, ,\nonumber \\ &&
M=\begin{cases} 1 & r=0\\ 2 & r=1\end{cases}\,  .
\een
Here $\tau=\tau_1+i\tau_2$ and the integration contour over $\tau$ runs over
$\tau_1$ with $\tau_2>0$ fixed.  Similarly the integration over $z$  runs over
its real part keeping the imaginary part fixed. 
The result is independent of $\tau_2$, but in order to avoid cancellations between
large contributions to the integrand, that happens for large $n$, we take 
$\tau_2$ to be small. The integrand is then large only when
$\tau_1$ is close to a rational number, and near each such point we use a
modular transformation to express $F^{(r,s)}$ in terms of a function whose
first argument has large imaginary part.

We first collect some useful results. Using
\begin{eqnarray} \label{ec.3}
\vt_2(-1/\tau,z/\tau)&=&(-i\tau)^{1/2}e^{i\pi z^2/\tau}\vt_4(\tau,z), \qquad
\vt_3(-1/\tau,z/\tau)=(-i\tau)^{1/2}e^{i\pi z^2/\tau}\vt_3(\tau,z), \nonumber\\
\Theta_{D_4}(-1/\tau)&=&\half(-i\tau)^2\,\Theta_{D_4^*}(\tau), \qquad
\phi_{-2,1}(-1/\tau,z/\tau)=\tau^{-2}e^{2\pi i z^2/\tau}\phi_{-2,1}(\tau,z)\, ,
\end{eqnarray}
where $\Theta_{D_4^*}(\tau)=\sum_{\lambda\in D_4^*}q^{\lambda^2/2}$, we get
\begin{eqnarray}\label{etrans}
F^{(1,0)}(\tau,z) &=& -\half\, e^{-2\pi i z^2/\tau}\,
F^{(0,1)}\Big(-{1\over\tau},{z\over\tau}\Big)\, , \nonumber\\
F^{(0,1)}(\tau,z) &=& - 2\, e^{-2\pi i z^2/\tau}\,
F^{(1,0)}\Big(-{1\over\tau},{z\over\tau}\Big)\, , \nonumber\\
F^{(0,0)}(\tau,z) &=& {1\over 4}\, e^{-2\pi i z^2/\tau}\,
\big[\Theta_{D_4^*}\,\phi_{-2,1}\big]\Big(-{1\over\tau},{z\over\tau}\Big)\, , \nonumber\\
F^{(1,1)}(\tau,z) &=& e^{-2\pi i z^2/\tau}\,
F^{(1,1)}\Big(-{1\over\tau},{z\over\tau}\Big)\, , \qquad
F^{(1,1)}(\tau+1,z)=F^{(1,0)}(\tau,z)\, .
\end{eqnarray}
Now, from \refb{ea.4}-\refb{ea.8} it follows that for large $\tau_2$,
\ben \label{ec.5}
F^{(0,1)}(\tau,z) &\simeq&  -{1\over 2}(e^{2\pi i z}+2+e^{-2\pi i z}), \nonumber \\
\Theta_{D_4^*}\phi_{-2,1}(\tau,z) &\simeq& e^{2\pi i z}-2+e^{-2\pi i z}\, , \nonumber \\
 F^{(1,0)}(\tau,z) &\simeq&   1, \qquad  F^{(1,1)}(\tau,z) \simeq 1\, .
\een
Using \refb{ec.3}-\refb{ec.5} we can find the behaviour of $F^{(r,s)}(\tau,z)$ 
near the saddle points that are relevant for computing $c^{(r,s)}(\Delta)$ for large
$\Delta$. We shall only consider the saddle points near integer values of $\tau$ since
the saddles near the fractional values of $\tau$ give exponentially suppressed
contribution compared to those at integer points.\footnote{This will be discussed
briefly at the end of this analysis.}
This leads to the following possibilities:
\begin{enumerate}
\item From  \refb{etrans}, \refb{ec.5}, we see that near $\tau=0$,
\be \label{ef00}
F^{(0,0)}(\tau,z) \simeq {1\over 4}\, e^{-2\pi i z^2/\tau} (e^{2\pi i z/\tau} + e^{-2\pi i z/\tau} -2)\, .
\ee
We shall use this to get the behaviour of $c^{(0,0)}(\Delta)$  for large $\Delta$.
In particular we shall see that the dominant contribution comes from the
$e^{2\pi i z/\tau}$ term inside the parentheses.
\item From    \refb{etrans}, \refb{ec.5}, we see that near $\tau=0$,
\be \label{ef10}
F^{(1,0)}(\tau,z) \simeq {1\over 4}\, e^{-2\pi i z^2/\tau} (e^{2\pi i z/\tau} + e^{-2\pi i z/\tau} +2)\, .
\ee
We shall use this to get the behaviour of $c^{(1,0)}(\Delta)$  for large $\Delta$.
\item From  \refb{etrans}, \refb{ec.5}, we see that near $\tau=0$,
\be \label{ef01}
F^{(0,1)}(\tau,z) \simeq -2\, e^{-2\pi i z^2/\tau}\, .
\ee 
Due to the absence of  $e^{2\pi i z/\tau}$ factor, its behaviour near $\tau\to 0$ is exponentially suppressed
compared to that of $F^{(0,0)}$ and $F^{(1,0)}$. For this reason, for large $\Delta$ the
behaviour of $c^{(0,1)}$ is exponentially suppressed and we can ignore it.
\item From  \refb{etrans}, \refb{ec.5}, we see that near $\tau=0$,
\be \label{ef11}
F^{(1,1)}(\tau,z) \simeq  e^{-2\pi i z^2/\tau}.
\ee
Due to the absence of  $e^{2\pi i z/\tau}$ factor, its behaviour near $\tau\to 0$ is exponentially suppressed
compared to that of $F^{(0,0)}$ and $F^{(1,0)}$. This gives 
exponentially suppressed contribution to $c^{(1,1)}(\Delta)$ and we can ignore it.
However we see from \refb{efourier} that
in this case the range of $\tau_1$ integral is from 0 to 2 and the last equation in
\refb{etrans} shows that $F^{(1,1)}$ near $\tau=1$ has the same behaviour as $F^{(1,0)}$
near $\tau=0$ which has been given in \refb{ef10}. This has the desired growth as $\tau\to 0$ and
gives the leading contribution to $c^{(1,1)}$.
\end{enumerate}

We shall now use this insight to find the asymptotic growth of $c^{(r,s)}(\Delta)$.
Let us begin with $c^{(0,0)}$. Using \refb{efourier}, \refb{etrans} we get
\be\label{ec.9}
c^{(0,0)}(4n-j^2) \simeq {1\over 4}\, \int_{0}^{1} d\tau_1 \int_0^1 dz\;
e^{-2\pi i (n\tau + j z)}\, e^{-2\pi i z^2/\tau} (e^{2\pi i z/\tau} + e^{-2\pi i z/\tau} -2)\, .
\ee
First consider the term  involving $e^{2\pi i z/\tau}$. We can write the corresponding
integral as
\be
{1\over 4}\, \int_{0}^{1} d\tau_1 
e^{-2\pi i n\tau}\, \int_0^1 dz\; 
\exp\left[-{2\pi i \over \tau} \left(z - {1\over 2}(1-\tau j)\right)^2  + {\pi i\over 2\tau}(1-\tau j)^2
\right]\, .
\ee
For $\tau$ close to zero
the $z$ integral is peaked around $z=1/2$. Since this is within the integration range of $z$,
we can carry out the integral using a saddle point method, and get
\be
{1\over 4}\,e^{-\pi i j}\,  \int_{0}^{1} d\tau_1 \, \sqrt{\tau\over 2i} \, 
\exp\left[-{1\over 2} \pi i\tau(4n - j^2)   + {\pi i\over 2\tau}
\right]\, .
\ee
For large $\Delta=4n-j^2$, the integrand is sharply peaked at the maximum of the
exponent:
\be
\tau= i\, (4n-j^2)^{-1/2}\, .
\ee
This is near the $\tau=0$ edge of the integration range. However we can avoid this by
taking the integration range over $\tau_1$ to be from $-1/2$ to $1/2$. Alternatively we have
to pick up similar large contribution from the $\tau=1$ end. The $\tau$ integral can now be
done via saddle point method, leading to
\be\label{ec.13}
{1\over 4} \,e^{-\pi i j}\, \Delta^{-1} \,e^{\pi\sqrt\Delta} ,
\qquad \Delta = 4n-j^2\, .
\ee
The contribution from the $e^{-2\pi i z/\tau}$ term in \refb{ec.9} can be analyzed similarly.
Now the saddle point of $z$ integration is close to $z=-1/2$, but since it lies outside the
integration range it does not contribute. Finally the $-2$ term can be analyzed similarly,
but now the saddle point is close to $z=0$ and after the $z$ integration we do not get the
$e^{\pi i/2\tau}$ factor in the integrand that was responsible for the large contribution to the
integral.  Hence the net contribution from $c^{(0,0)}$ comes from \refb{ec.13}:
\be
c^{(0,0)}(4n-j^2) \simeq {1\over 4\Delta} (-1)^{j} \, e^{\pi\sqrt\Delta}\, .
\ee

Similarly, using \refb{ef10}, we get
\be
c^{(1,0)}(\Delta) \simeq {1\over 8\Delta} (-1)^{j} \, e^{\pi\sqrt\Delta}\, .
\ee
In this calculation we get an extra factor of 1/2 since $M=2$ in \refb{efourier}.\footnote{ In fact  $c^{(1,0)}(\Delta)=(-1)^j\,\bar p(\Delta)$ exactly, where $\bar p(n)$
is the number of overpartitions of $n$~\cite{overpartitions}, with generating function
$\prod_{k\ge 1}(1+x^k)/(1-x^k)$.}
Since the range of $\tau_1$ integration is from 0 to 2, we also have a second
potential saddle at $\tau=1$, but near this point the contribution is exponentially
suppressed due to the last equation in \refb{etrans} and \refb{ef11}.

According to \refb{efourier}, $c^{(1,1)}$ involves integration over $F^{(1,1)}$.
We see from \refb{ef11} that $F^{(1,1)}$ is suppressed near $\tau=0$. However,
the last equation of \refb{etrans} and \refb{ef10} show that $F^{(1,1)}$ gets a
large contribution from $\tau=1$ region. This can be computed by a shift of $\tau$ by
1 that relates it to $c^{(1,0)}$ ,  except for a factor of $e^{-2\pi i n}$  from 
\refb{efourier}.
Hence we get
\be
c^{(1,1)}(\Delta)  = e^{-2\pi i n} \, c^{(1,0)} \simeq {1\over 8\Delta} (-1)^{j+2n} 
\, e^{\pi\sqrt\Delta}\, .
\ee
Note that $n$ can take values integer + half, hence $(-1)^{2n}$ factor is non-trivial.

Finally let us briefly discuss why $c^{(0,1)}$ is exponentially suppressed.
We see from \refb{ef01} that $F^{(0,1)}$ has an exponentially suppressed contribution
near $\tau=0$. Hence we do not get a large contribution from here. We could go
near some other fraction $a/c$ lying in the range $0\le\tau<1$ and get large contributions
from there but these points are obtained from $\tau=i\infty$ by an $SL(2,Z)$ transformation of
the form $(a\tau+b)/(c\tau+d)$ with $c\ge 2$.  As a result the analog of the
$e^{-2\pi i z^2/\tau}$ and $e^{\pm 2\pi i z/\tau}$ factors in \refb{ef00}-\refb{ef11}
will be of the form $e^{-2\pi i c z^2/(c\tau-a)}$ and $e^{\pm 2\pi i z/(c\tau-a)}$ respectively. 
Computation of the integral via saddle point method will now produce an exponential
term of the form $e^{\pi \sqrt{\Delta}/|c|}$ which will be suppressed compared to the 
leading terms $e^{\pi \sqrt{\Delta}}$ for $|c|>1$.

\sectiono{Construction of the duality transformation $\tau$} \label{staudef}

\def\tg{\widetilde g}
\def\tS{\widetilde S}
\def\wt{\widetilde}
\def\ZZ{\mathbb{Z}}
\def\cL{{\cal L}}
\def\cL{D_4^*}
\def\st{*}

In this appendix we shall construct the duality transformation $\tau$ introduced in
section \ref{sduality}.

We begin by listing the charges that will be relevant in our analysis. They are 
\begin{center}
\begin{tabular}{ll}
\toprule
symbol & charge \\
\midrule
$n$ & momentum along $S^1$\\
$w=Q_1$ & winding of the fundamental string along $S^1$\\
$N_5=-Q_5$ & number of NS5-branes on $T^4\times S^1$ (negative for anti-branes)\\
$p^0=2K$ & twice the number of Kaluza--Klein monopoles of $\tS^1$\\
$\wt K$ & the number of Kaluza--Klein monopoles of $S^1$\\
$\wt n$ & momentum along $\tS^1$\\
$\beta_3=2\wt w$ & twice the winding of the fundamental string along $\tS^1$\\
$\beta_2=2\wt N_5$ & twice the charge of NS5-branes on $T^4\times\tS^1$\\
$p$ & momentum and winding along $T^4$ (four components)\\
$r$ & RR charges of branes not wrapping $S^1$ (four components)\\
$s$ & RR charges of branes wrapping $S^1$ (four components)\\
$\widehat p,\widehat r,\widehat s$ & magnetic partners of $p$, $r$, $s$\\
\bottomrule
\end{tabular}
\end{center}
Since usually for D-branes we do not distinguish between electric and magnetic charges,
the terminology above may be somewhat confusing. What we mean by $r$ corresponds to D-brane
charges obtained by the action of the string string duality transformation $\sigma$ on 
the charge $p$. Similarly $\wh r$ correspond to 
D-brane
charges obtained by the action of the string string duality transformation $\sigma$ on 
the charge $\wh p$. $s$ and $\wh s$ do not mix with $p$ or $\wh p$ under string string duality.

The initial state has
\be\label{einit}
w=Q_1,\qquad N_5=-Q_5,\qquad p^0=2K,\qquad n,\ \wt n\ \hbox{arbitrary},
\ee
and all other charges zero.  Here $Q_1$ and $Q_5$ are positive integers with
$\gcd(Q_1,Q_5)=1$. In section \ref{sduality} $\tau$ is applied to the pairs $(Q_1,Q_5)$
and $(K,Q_1Q_5)$, which requires both conditions in \refb{efo4new}. In section \ref{stypeii}
it is also applied to states with $\wt n=J\ne 0$.  $\tau$ should transform this to a state 
\be \label{efinx}
w=1,\qquad  N_5=-Q_1Q_5\, , \qquad  p^0=2K,\qquad n,\ \wt n\ \hbox{arbitrary}\, .
\ee

We begin by setting up some notation.
For a four dimensional vector $x=(x_0,x_1,x_2,x_3)$ we write 
$x\cdot y$ for the ordinary scalar product,
$x^2=x\cdot x$ and define
\be
\wt x=(x_0,-x_1,-x_2,-x_3),\qquad
M(x)=\begin{pmatrix}x_0&-x_1&-x_2&-x_3\\ x_1&x_0&-x_3&x_2\\ x_2&x_3&x_0&-x_1\\ x_3&-x_2&x_1&x_0\end{pmatrix},
\qquad x\st y\equiv M(x)\,y^T\, .
\ee
We also introduce a special four dimensional vector
\be
e_0\equiv(1,0,0,0)\, .
\ee
The product $x\st y$ is bilinear and satisfies
\be\label{eprodxy}
(x\st y)^2=x^2\,y^2,\qquad \wt x\st x=x^2\,e_0,\qquad e_0\st x=x\st e_0=x,\qquad
\wt{x\st y}=\wt y\st\wt x\, .
\ee
The lattice $D_4^*$ is
\be
\cL=\ZZ^4\cup\big(\ZZ+\half\big)^4\, ,
\ee
and $D_4\subset\cL$ denotes the vectors with integer components whose sum is
even. $\cL$ is closed under the product $\st$. For a real four-vector $v$ we
denote by $[v]$ a vector of $\cL$ nearest to $v$; it satisfies
$(v-[v])^2\le\half$. It is found by comparing the nearest vector in $\ZZ^4$ with
the nearest vector in $(\ZZ+\half)^4$.  
When several vectors are equally near, any of them may be used. In the
tables below we have made a natural choice in each such case.

The charges on which the duality transformations below act take
values in a lattice that we shall call the charge lattice. In it $w$, $N_5$ and
$\wt n$ are integers, and $p^0$, $\beta_2$ and $\beta_3$ are even integers.
The vectors $p$, $r$ and $s$ lie in $D_4^*$, while their magnetic partners
$\widehat p$, $\widehat r$ and $\widehat s$ lie in the smaller lattice $D_4$.

Next we shall introduce the action of various duality transformations on the charges:\\

\noindent {\bf String-string duality $\sigma$}
\be\label{esig}
\sigma:\quad w\leftrightarrow N_5,\quad \beta_2\leftrightarrow\beta_3,\quad
p\to\wt r,\quad r\to\wt p,\quad s\to\wt s,\quad
\widehat p\to\wt{\widehat r},\quad \widehat r\to\wt{\widehat p},\quad \widehat s\to\wt{\widehat s}\, ,
\ee
with $n$, $\wt n$, $p^0$ unchanged, and $\sigma^2=1$. The above relations may be
taken to be the choice of basis for the RR charges once we have chosen a
basis for lattice vectors in $D_4$.\\

\noindent{\bf T-dualities on $T^4\times\tS^1$} \\
For four-vectors $b$, $c$ there are two transformations, $U(b)$ and $L(c)$.
\begin{eqnarray}\label{eU}
U(b):&&\wt n\to\wt n-2\,b\cdot p+b^2\,\beta_3,\qquad p\to p-\beta_3\,b,\nonumber\\
&&N_5\to N_5-2\,b\cdot\widehat p-b^2\,p^0,\qquad \widehat p\to\widehat p+p^0\,b,\nonumber\\
&&s\to s+\wt{\widehat r\st b},\qquad r\to r+\wt{b\st\widehat s}\, ,
\end{eqnarray}
\begin{eqnarray}\label{eL}
L(c):&&\beta_3\to\beta_3-2\,c\cdot p+c^2\,\wt n,\qquad p\to p-\wt n\,c,\nonumber\\
&&p^0\to p^0+2\,c\cdot\widehat p-c^2\,N_5,\qquad \widehat p\to\widehat p-N_5\,c,\nonumber\\
&&\widehat s\to\widehat s+\wt{r\st c},\qquad \widehat r\to\widehat r+\wt{c\st s}\, .
\end{eqnarray}
In each case the right hand sides are evaluated on the charges before the
transformation, and all charges not listed are unchanged. In particular $n$
and $w$ are unchanged by both. The inverses are $U(-b)$ and $L(-c)$. The
transformations preserve the charge lattice for
\be
b\in\half D_4,\qquad c\in D_4\, .
\ee
$U(b)$ and $L(c)$ are the two types of null rotation of the $SO(1,5)$
T-duality group acting on $(\wt n,\beta_3,p)$, which preserves
$\wt n\beta_3-p^2$.

Let us define
\be
b_0\equiv \half(1,1,0,0)\, ,
\ee
and, for $\zeta\in\cL$, 
\be\label{ec}
c(\zeta)\equiv -\big(\zeta_0-\zeta_1,\ \zeta_0+\zeta_1,\ \zeta_2-\zeta_3,\ \zeta_2+\zeta_3\big)\, .
\ee
$c(\zeta)$ is a vector of $D_4$. We define $R(\zeta)$ and $\wt R(y)$
to be the following sequence of
elementary dualities:
\be\label{eR}
R(\zeta) = U(b_0) \sigma L(c) \sigma U(-b_0) \sigma L(-c) \sigma\, ,
\ee
\be \label{eRt}
\wt R(y) =\sigma R(\wt y) \sigma\, , \qquad y \in \cL\, ,
\ee
with the rightmost factor acting first. 
On states for which all charges other than $n$, $\wt n$, $w$, $N_5$, $p^0$ and $s$
vanish, these act as
\begin{eqnarray}\label{eRact}
R(\zeta)&:& w\to w,\qquad s\to s+w\,\zeta,\qquad N_5\to N_5+2\,\zeta\cdot s+\zeta^2\,w\, ,\nonumber\\
\wt R(y)&:& N_5\to N_5,\qquad s\to s+N_5\,y,\qquad w\to w+2\,y\cdot s+y^2\,N_5\, ,
\end{eqnarray}
with $n$, $\wt n$ and $p^0$ unchanged and no other charge generated. Both preserve
\be\label{einv}
w\,N_5-s^2\, .
\ee
These are the two types of null rotation of a second $SO(1,5)$, acting on
$(N_5,w,s)$.

We are now ready to describe the algorithm that takes us from \refb{einit} to \refb{efinx}.
Given positive integers $Q_1$, $Q_5$ with $\gcd(Q_1,Q_5)=1$, we proceed as follows:
\begin{enumerate}
\item Let $v$ be the smallest non-negative integer for
which $1+Q_5v$ is divisible by $Q_1$, and let $u=(1+Q_5v)/Q_1$. Then
\be
u\,Q_1-v\,Q_5=1\, .
\ee
\item Next we choose vectors $x,y\in\ZZ^4$ with $x^2=u$, $y^2=v$.
This is always possible since every non-negative integer is a sum of four
squares.
\item Let $g$ denote a general duality transformation. 
We begin by setting $g$ to be the identity transformation. Then we update $g$
following the steps given below.
\begin{enumerate}
\item If $x\ne 0$ and $y=0$, stop.
\item If $x\ne0$ and $x^2\ge y^2$: let
$q=-\big[\,\wt y\st x/y^2\,\big]$, replace $x$ by $x+y\st q$, and 
take $g\to R(-\wt q)\, g$.
\item If $x\ne0$ and $x^2<y^2$: let
$q=-\big[\,\wt x\st y/x^2\,\big]$, replace $y$ by $y+x\st q$, and take
$g\to \wt R(-q) \, g$.
\item If $x=0$, take $g\to \wt R(e_0) R(-e_0) g$ and then stop.
\item If $x\ne 0$, go back to the first step and repeat the process.
\end{enumerate}
\item Apply $g$ obtained at the end of the last step to the initial state \refb{einit}. 
The result has $w=1$.
\item  Let $s$ be the RR charge at this stage. Take $g\to R(-s) g$.
\end{enumerate}
The duality transformation $g$ obtained at the end of this step gives $\tau$.
Action of $\tau$ on the initial states \refb{einit} gives the final state \refb{efinx}.

We shall now explain why it works.
First note that 
in step 3(b) the new $x$ satisfies
$x^2\le\half y^2$, and in step 3(c) the new $y$ satisfies $y^2\le\half x^2$, by
\eqref{eprodxy} and the property of $[\ \cdot\ ]$. Hence the smaller of $x^2$,
$y^2$ decreases by at least a factor of 2 at each step, and the loop ends.

For vectors $x,y$ and a state with charges
$(N_5,w,s)$ let us define
\be\label{ePhi}
\Phi=x^2\,w+y^2\,N_5+2\,(\wt x\st y)\cdot s\, .
\ee
One can check that 
each step of the reduction described above
leaves $\Phi$ unchanged. Now initially $s=0$ and
$\Phi=uQ_1-vQ_5=1$. At the end, if  $y=0$ then $\Phi=x^2w$. Since $x^2$ is a
positive integer and $w$ an integer, $x^2=1$ and $w=1$. On the other hand if
$x=0$ at the end, then $\Phi=y^2 N_5$ and by our previous argument we have
$y^2=1$, $N_5=1$. This is not the desired configuration. But now the action of
$R(-e_0)$ has the
effect of replacing $(x=0,y)$ by $(x=y, y)$ and follow up action of $\wt R(e_0)$
has the effect of replacing $(x,y)$ by $(x, y-x)$. Hence the final result is $(y,0)$.
Our previous argument then tells us that we have $w=1$.

At this stage $s$ may still be non-zero. In the final step 
with $w=1$, $R(-s)$ sets $s$ to zero by
\eqref{eRact}. The invariant \eqref{einv} is $-Q_1Q_5$ throughout, so that
$N_5=-Q_1Q_5$ at the end.

Below we give some examples of these transformations. 
In the tables the first column gives the transformation, the second the vector
$c$ entering its expansion \eqref{eR} (for $\wt R(y)$ this is $c(\wt y)$), and
the remaining columns the charges after the transformation.

\noindent{\underline{$Q_1=3$, $Q_5=7$}}: \quad
For this we have
$v=2$, $u=5$, $x=(2,1,0,0)$, $y=(1,1,0,0)$.
\begin{center}
\begin{tabular}{llrrl}
\toprule
transformation & $c$ & $N_5$ & $w$ & $s$\\
\midrule
start & & $-7$ & $3$ & $(0,0,0,0)$\\
$R(2,0,0,0)$ & $(-2,-2,0,0)$ & $5$ & $3$ & $(6,0,0,0)$\\
$\wt R(-1,1,0,0)$ & $(0,2,0,0)$ & $5$ & $1$ & $(1,5,0,0)$\\
$R(-1,-5,0,0)$ & $(-4,6,0,0)$ & $-21$ & $1$ & $(0,0,0,0)$\\
\bottomrule
\end{tabular}
\end{center}

\noindent{\underline{$Q_1=5$, $Q_5=13$}}: \quad For this we have
$v=3$, $u=8$, $x=(2,2,0,0)$, $y=(1,1,1,0)$.
\begin{center}
\begin{tabular}{llrrl}
\toprule
transformation & $c$ & $N_5$ & $w$ & $s$\\
\midrule
start & & $-13$ & $5$ & $(0,0,0,0)$\\
$R(1,0,1,-1)$ & $(-1,-1,-2,0)$ & $2$ & $5$ & $(5,0,5,-5)$\\
$\wt R(1,0,-1,1)$ & $(-1,-1,-2,0)$ & $2$ & $1$ & $(7,0,3,-3)$\\
$R(-7,0,-3,3)$ & $(7,7,6,0)$ & $-65$ & $1$ & $(0,0,0,0)$\\
\bottomrule
\end{tabular}
\end{center}

\noindent{\underline{$Q_1=11$, $Q_5=3$}}: \quad For this we have
$v=7$, $u=2$, $x=(1,1,0,0)$, $y=(2,1,1,1)$. Here the reduction ends through
step 3(d).
\begin{center}
\begin{tabular}{llrrl}
\toprule
transformation & $c$ & $N_5$ & $w$ & $s$\\
\midrule
start & & $-3$ & $11$ & $(0,0,0,0)$\\
$\wt R(2,0,1,0)$ & $(-2,-2,1,1)$ & $-3$ & $-4$ & $(-6,0,-3,0)$\\
$R(-1,-1,0,0)$ & $(0,2,0,0)$ & $1$ & $-4$ & $(-2,4,-3,0)$\\
$R(-1,0,0,0)$ & $(1,1,0,0)$ & $1$ & $-4$ & $(2,4,-3,0)$\\
$\wt R(1,0,0,0)$ & $(-1,-1,0,0)$ & $1$ & $1$ & $(3,4,-3,0)$\\
$R(-3,-4,3,0)$ & $(-1,7,-3,-3)$ & $-33$ & $1$ & $(0,0,0,0)$\\
\bottomrule
\end{tabular}
\end{center}

\sectiono{Computation of partition function of type II states}  \label{scaseii}

In this appendix we shall 
compute the contribution from individual pieces in \refb{ezfactor}. Since the supersymmetries
preserved by the brane all come from the left-chiral sector which had two unbroken
supersymmetries to begin with, the analysis proceeds along the lines of 
\cite{0605210,0708.1270} and we can borrow the results from these papers.
Let us define
\be
x=e^{2 \pi i \rho}, \qquad y=e^{2\pi i v}\, .
\ee

The contribution
to $Z_\mathrm{NS5}$ in the KK monopole background can be computed by noting that 
with the hierarchy that we have assumed, the anti-F1-branes do not affect the dynamics of
the NS-5-brane. Hence we can compute the partition function of the NS 5-brane by ignoring
the effect of the anti-F1-brane. Next we note that
via the
string string duality discussed in footnote \ref{fo3} it gets mapped to 
F1-brane in KK monopole background with one unit of winding along $S^1$. 
Hence we can just compute the partition function of 
the F1-brane in the KK monopole background. 
This has four world-volume scalars along $T^4$ that are neutral
under $SU(2)_+\times SU(2)_-$ rotation and hence carry no $\wt S^1$ momentum.
But they are twisted under $\wt g$ and hence have half-integer modes. 
Hence they contribute $\prod_{k=0}^\infty (1-x^{(2k+1)/2})^{-4}$ to the partition function.
We also have four world-volume scalars along directions transverse to 
$T^4\times S^1$. These transform in the (2,2) representation of 
$SU(2)_+\times SU(2)_-$  and hence carry $\wt S^1$ momentum $\pm 1$.
They are $\wt g$ invariant and hence are not twisted. Hence the non-zero mode
contribution to the partition function of these bosons is $\prod_{k=1}^\infty
(1-x^k y)^{-2} (1-x^k y^{-1})^{-2}$.

To find the partition function of the fermions we regard the F1-brane as a soliton in the
theory and note
from table \ref{t1} that before orbifolding, the F1-brane  in flat space-time
breaks 16 supersymmetries corresponding to setting $a=+$ for $\eps_L$ 
and
$a=-$ for $\eps_R$.  Hence its world-sheet theory will have 
16 goldstino fermions carrying these quantum numbers.
In order that the momentum excitations preserve the final
unbroken supersymmetry, we need to restrict to $a=+$ for $\eps_L$ and $\eps_R$.
Hence the goldstino fermions that can be excited all come from $a=+$ modes of $\eps_L$.
They are
\begin{equation} 
\eps_L:(+,+,+), \  (+,-,-)\, .
\end{equation}
Of these the $b=+$ modes carry no $\wt S^1$ momentum and $b=-$ modes carry
$\pm 1$ unit of $\wt S^1$ momentum. It also follows from \refb{e1.1} that of them
$(+,+,+)$ is $\wt g$ even and hence untwisted and $(+,-,-)$
is $\wt g$ odd and
twisted. This gives the partition function of the fermions to be
\be
\prod_{k=1}^\infty (1 - x^{k})^4 \prod_{k=0}^\infty  (1 - x^{(2k+1)/2}y)^2
 (1 - x^{(2k+1)/2}y^{-1})^2\, .
\ee
Hence the total partition function of the NS 5-brane is given by
\ben \label{ezns5}
Z_\mathrm{NS5} (\rho, v) & = & \prod_{k=1}^\infty \left\{ (1 - x^{k})^4(1-x^k y)^{-2} (1-x^k y^{-1})^{-2}\right\}  \times
\nonumber \\ && 
\prod_{k=0}^\infty \left\{ (1 - x^{(2k+1)/2}y)^2
(1 - x^{(2k+1)/2}y^{-1})^2 (1-x^{(2k+1)/2})^{-4}\right\}\, .
\een
The zero modes of the untwisted fields have already been accounted for in section \ref{stypeii}.

Next we turn to the computation of the partition function of anti-F1-branes  moving
inside NS 5-branes. For this we need to compute $\wt N$ appearing in \refb{eprodxx}, -- the
index of a single anti-F1-brane, wound $w$ times around $S^1$ and carrying $\ell$ 
units of momentum along $S^1$ and $j$ units of momentum along $\wt S^1$ and
momentum $\lambda$ along $T^4$ belonging to the $\wt g$ 
invariant  $D_4^*$ weight
lattice. As in \refb{edeffr} we define, on the world-volume theory of this anti-F1-brane,
\begin{equation} \label{edeffrnew}
\wt F^{(r,s)}(\tau,z, u)=\frac12\, {\rm Tr}_{RR;\gt^r}\left[\gt^s(-1)^{F_L+F_R}e^{2\pi i\tau L_0}
e^{2\pi i zF_L} e^{2\pi i u \cdot \lambda}\right] \, .
\ee
If $\wt F$ has an expansion of the form
\be
\wt F^{(r,s)}(\tau,z, u) 
= \sum_{\ell, j, \lambda} A^{(r,s)}(\ell, j, \lambda) \, e^{2\pi i \ell\tau + 2\pi i j z + 2\pi i u \cdot \lambda}\, ,
\ee
then we have
\be \label{ee.7}
\wt N(w, \ell, j, \lambda) = \sum_{s=0}^1  e^{ - 2\pi i s\ell}\, A^{(r,s)}(\ell w, j, \lambda), \quad
r = w \ \hbox{mod} \ 2\, .
\ee
Thus in order to calculate $\wt N(w,\ell, j,\lambda)$ we need to compute $\wt F^{(r,s)}$.

As in the case of appendix \ref{sa}, the world-volume theory on the anti F1-brane contains
four free bosons and four free fermions. However there is one crucial difference: since the
orientation has been reversed, supersymmetry now forces the momentum carrying
excitations to be right-movers.
As a result $\wt g$ does not act on the bosons, and as before, 
these bosons do not carry $SU(2)_-$
charge. 
The non-momentum carrying left chiral 
bosons are $\wt g$ odd and do not carry $SU(2)_-$ quantum
numbers.
The quantum numbers of the fermions can be figured out by noting that they are the
goldstinos associated with the breaking of 8 of the 16 supersymmetries that are unbroken
by the NS 5-brane. From table \ref{t1} we see that these include $\eps_L$ with
$(a=-,b=+)$ and $\eps_R$ with $(a=+, b=-)$. Since exciting momentum along $S^1$ requires
$a=+$ for both $\eps_L$ and $\eps_R$, the momentum carrying right moving fermions 
that can be excited on the 
anti F1-brane correspond to $(+,-,-)$ spinor of $\eps_R$. Since $b=-$, these  carry $2J_3=\pm 1$
of $SU(2)_-$. Furthermore from \refb{e1.1} we see that these are
$\wt g$ even.  The non-momentum carrying left-chiral fermions correspond to $\eps_L=(-,+,-)$.
They are $\wt g$ odd and do not carry any $SU(2)_-$ quantum number.

It is also important to contrast the trace in \refb{edeffrnew} with that in \refb{edefnlj},
where the prime on the trace denoted removal of the $\psi_R$ zero modes and restriction
to vanishing $U(1)^4_R$ charge. Here the trace carries no prime: the zero modes of the
left-moving fermions are not removed, 
since $\eps_L:(-,+,-)$ is not a supersymmetry
of the $N=6$ theory. The $U(1)^4_R$ charge is now the momentum
$\lambda$ of the right-movers, which we keep.

With this information we can proceed to compute the $\wt F^{(r,s)}$. First we note that in the
untwisted sector ($r=0)$ the left-chiral
fermions have zero modes that do not carry any $SU(2)_-$ quantum number. Hence the
trace over these states vanishes, and gives
\be
\wt F^{(0,0)}=0\, .
\ee
For $\wt F^{(0,1)}$ the insertion of $\wt g$ into the trace
makes this contribution non-zero and gives  a factor of $(i+i)^2=-4$. 
Hence we get
\ben
\wt F^{(0,1)} &=& {1\over 2} \times   (-4) \times  ((-y)^{1/2}+ (-y)^{-1/2})^2 \times 
\prod_{k=1}^\infty (1- q^k)^{-4} (1-q^k y)^2 (1-q^k y^{-1})^2
\, \Theta_{D_4}(\tau,u)\nonumber \\
&=& 2\,  \phi_{-2,1} (\tau, z)\, \Theta_{D_4}(\tau,u) \, ,
\een
where $\phi_{-2,1}$ has been defined in \refb{e4.7xx},
\be
\Theta_{D_4}(\tau,u)=\sum_{\lambda\in D_4} q^{\lambda^2 / 2} e^{ 2\pi i \lambda \cdot u}\, , \qquad
\Theta_{D_4^*}(\tau,u)=\sum_{\lambda\in D_4^*} q^{\lambda^2 / 2} e^{ 2\pi i \lambda \cdot u}\, ,
\ee
and from now on $q=e^{2\pi i\tau}$ and $y=e^{2\pi i z}$, as in appendix \ref{sa}.
The sum over $D_4$ can be understood as follows. To begin with 
we have $p_L,p_R\in D_4^*$ with
the restriction that $p_L-p_R\in D_4$. Now since the left-movers are odd under $\wt g$, the
action of $\wt g$ takes $p_L$ to $-p_L$ and hence the trace 
gets contribution from only the $p_L=0$ states. This forces $p_R$ to be in $D_4$.

Next we turn to
$\wt F^{(1,0)}$. This 
receives contribution from twisted sector states. Since the momentum carrying right-chiral
bosons and fermions are $\wt g$ invariant, their partition function remains the same as
for  $\wt F^{(0,1)}$.
The non-momentum carrying left-chiral bosons and fermions are $\wt g$ 
odd and hence they do not
have any zero mode.  The absence of fermionic zero modes implies that $\wt F^{(1,0)}$
no longer vanishes. 
The absence of bosonic zero modes implies that there are no left-moving momenta $p_L$
and the condition $p_L-p_R\in D_4$ becomes redundant. Hence we get $p_R\in D_4^*$ and,
\ben
\wt F^{(1,0)} &=&   {1\over 2} \times  2 \times  ((-y)^{1/2}+(-y)^{-1/2})^2 \times 
\prod_{k=1}^\infty (1- q^k)^{-4} (1-q^k y)^2 (1-q^k y^{-1})^2
\, \Theta_{D_4^*}(\tau,u)\nonumber \\
&=&  - \phi_{-2,1} (\tau,z)\,  \Theta_{D_4^*}(\tau,u)\, .
\een
The factor of $2$ comes from the two fold degeneracy discussed in \refb{emult} and the
overall sign follows from the fact that odd powers of $y$ have $2J_{3L}$
odd and hence $(-1)^{F_L}=-1$.

Finally, $\wt F^{(1,1)}$ is computed from
\be
\wt F^{(1,1)}(\tau,z,u) = \wt F^{(1,0)}(\tau+1, z, u)= -  \phi_{-2,1} (\tau,z)\, 
\Theta_{D_4^*}(\tau+1,u)\, .
\ee

Now $\phi_{-2,1}(\tau,z)$ is a weak Jacobi form and has an expansion of the form:
\be 
\phi_{-2,1}(\tau,z) = \sum_{m,j} \wt c(4m -j^2) q^m y^j \, .
\ee
Using this we can write
\be
\wt F^{(0,1)}(\tau, z, u) = 2\sum_{m,\, j, \, \lambda\in D_4} \wt c (4m-j^2 - 2\lambda^2) 
q^m y^j e^{2\pi i \lambda \cdot u}\, ,
\ee
\be
\wt F^{(1,0)}(\tau, z, u) = -\sum_{ m \in \ZZ/2, \, j, \, \lambda\in D_4^*} \wt c (4m-j^2 - 2\lambda^2) 
q^m y^j e^{2\pi i \lambda \cdot u}\, ,
\ee
and 
\be
\wt F^{(1,1)}(\tau, z, u) = -\sum_{ m \in \ZZ/2, \,  j, \, \lambda\in D_4^*} (-1)^{\lambda^2}\,
\wt c (4m-j^2 - 2\lambda^2)  
q^m y^j e^{2\pi i \lambda \cdot u}\, ,
\ee
This gives, using \refb{ee.7},
\begin{equation}
\wt N (w,\ell,j,\lambda)=2\,\eta_{w,\ell, \lambda}\ 
\wt c(4\ell w-j^2-2\lambda^2)\, , \qquad \lambda\in D_4^*\, 
\ee
where 
\be
\eta_{w,\ell, \lambda}= \begin{cases} 1 \ \hbox{if $w$ and $2\ell$ are both even and $\lambda\in D_4$}, \\
0 \ \hbox{if $w$ is even and $\lambda\not \in D_4$}, \\
0 \ \hbox{if $w$ is odd and  $\lambda^2 \ne 2\ell$ mod 2}, \\
-1 \ \hbox{otherwise.}
\end{cases} 
\ee

\end{document}